\documentclass[twocolumn,linenumbers]{aastex701}

\usepackage{amsmath}
\usepackage{xcolor}
\let\tablenum\relax
\usepackage{needspace}
\usepackage{siunitx}
\usepackage{xspace}
\usepackage{wrapfig}
\usepackage{enumitem}
\newcommand{\pros}{\textsc{Prospector}}
\newcommand{\densebasis}{\textsc{Dense Basis}\xspace}
\newcommand{\prosb}{\textsc{Prospector}-$\beta$}
\newcommand{\eazy}{\textsc{EA$z$Y}}
\newcommand{\qgcos}{MINERVA-COSMOS-QG-z6}
\newcommand{\qguds}{MINERVA-UDS-QG-z6}
\newcommand{\qgseven}{RUBIES-UDS-QG-z7}
\newcommand{\grizli}{\textsc{Gri$z$li}}
\newcommand{\arc}[1]{\ang[angle-symbol-over-decimal]{ ; ;{#1}}}

\makeatletter
\AtBeginDocument{%
  \let\raggedcolumn@sw\@firstoftwo
  \raggedbottom

  \setlength{\textfloatsep}{6pt}
  \setlength{\intextsep}{6pt}
}
\makeatother

\shorttitle{Massive $z\sim6$ Quiescent Galaxies with Medium Bands in MINERVA}
\shortauthors{Robbins et al.}

\begin{document}

\title{MINERVA Medium Band JWST Photometry Reveals Two Newly Discovered Massive Quiescent Galaxies at $z\sim6$}

\correspondingauthor{Luke Robbins}
\email{andrew.robbins@tufts.edu}

\author[0000-0002-6265-2675]{Luke Robbins}
\affiliation{Department of Physics and Astronomy, Tufts University, 574 Boston Avenue, Suite 304, Medford, MA 02155, USA}
\email{andrew.robbins@tufts.edu}

\author[0000-0001-9002-3502]{Danilo Marchesini}
\affiliation{Department of Physics and Astronomy, Tufts University, 574 Boston Avenue, Suite 304, Medford, MA 02155, USA}
\email{danilo.marchesini@tufts.edu}

\author[0000-0002-9330-9108]{Adam Muzzin}
\affiliation{Department of Physics and Astronomy, York University, 4700 Keele St., Toronto, Ontario, M3J 1P3, Canada}
\email{muzzin@yorku.ca}

\author[0000-0002-1714-1905]{Katherine A. Suess}
\affiliation{Department for Astrophysical \& Planetary Science, University of Colorado, Boulder, CO 80309, USA}
\email{kasu8993@colorado.edu}

\author[0000-0001-8367-6265]{Tim B. Miller}
\affiliation{Center for Interdisciplinary Exploration and Research in Astrophysics (CIERA), Northwestern University, 1800 Sherman Ave, Evanston, IL 60201, USA}
\email{timothy.miller@northwestern.edu}

\author[0000-0002-8909-8782]{Stacey Alberts}
\affiliation{AURA for the European Space Agency (ESA), Space Telescope Science Institute, 3700 San Martin Dr., Baltimore, MD 21218, USA}
\email{salberts@stsci.edu}

\author[0000-0003-3983-5438]{Yoshihisa Asada}
\thanks{Dunlap Fellow}
\affiliation{David A. Dunlap Department of Astronomy \& Astrophysics, University of Toronto, 50 St. George Street, Toronto, ON M5S 3H4, Canada}
\affiliation{Waseda Research Institute for Science and Engineering, Faculty of Science and Engineering, Waseda University, 3-4-1 Okubo, Shinjuku, Tokyo 169-8555, Japan}
\email{yoshi.asada@utoronto.ca}

\author[0000-0003-2680-005X]{Gabriel Brammer}
\affiliation{Cosmic Dawn Center (DAWN), Copenhagen, Denmark}
\affiliation{Niels Bohr Institute, University of Copenhagen, Jagtvej 128, DK-2200 Copenhagen N, Denmark}
\email{gabriel.brammer@nbi.ku.dk}

\author[0000-0001-9978-2601]{Aidan P. Cloonan}\thanks{NSF Graduate Research Fellow}
\affiliation{Department of Astronomy, University of Massachusetts, Amherst, MA 01003, USA}
\email{apcloonan@umass.edu}

\author[0000-0002-7031-2865]{Sam E. Cutler}
\affiliation{Department of Physics and Astronomy, Tufts University, 574 Boston Avenue, Suite 304, Medford, MA 02155, USA}
\email{sam.cutler@tufts.edu}

\author[0000-0002-2057-5376]{Ivo Labb\'e}
\affiliation{Centre for Astrophysics and Supercomputing, Swinburne University of Technology, Melbourne, VIC 3122, Australia}
\email{ivolabbe@gmail.com}

\author[0000-0003-3243-9969]{Nicholas S. Martis}
\affiliation{University of Ljubljana, Faculty of Mathematics and Physics, Jadranska ulica 19, SI-1000 Ljubljana, Slovenia}
\email{nicholas.martis@fmf.uni-lj.si}

\author[0000-0001-7300-9450]{Ikki Mitsuhashi}
\affiliation{Department for Astrophysical \& Planetary Science, University of Colorado, Boulder, CO 80309, USA}
\email{ikki0913astr@gmail.com}

\author[0000-0001-8592-2706]{Alexandra Pope}
\affiliation{Department of Astronomy, University of Massachusetts, Amherst, MA 01003, USA}
\email{pope@astro.umass.edu}

\author[0000-0002-1917-1200]{Anna Sajina}
\affiliation{Department of Physics and Astronomy, Tufts University, 574 Boston Avenue, Suite 304, Medford, MA 02155, USA}
\email{annie.sajina@gmail.com}

\author[0000-0001-8830-2166]{Ghassan T. E. Sarrouh}
\affiliation{Department of Physics and Astronomy, York University, 4700 Keele St., Toronto, Ontario, M3J 1P3, Canada}
\email{gsarrouh@yorku.ca}

\author[0000-0003-1078-9706]{Monu Sharma}
\affiliation{Departament d'Astronomia i Astrofisica, Universitat de Valencia, C. Dr. Moliner 50, E-46100 Burjassot, Valencia, Spain}
\email{mnushv@gmail.com}

\author[0000-0001-7768-5309]{Mauro Stefanon}
\affiliation{Departament d'Astronomia i Astrofisica, Universitat de Valencia, C. Dr. Moliner 50, E-46100 Burjassot, Valencia, Spain}
\affiliation{Unidad Asociada CSIC ``Grupo de Astrofisica Extragalactica y Cosmologi'' (Instituto de Fisica de Cantabria - Universitat de Valencia)}
\email{mauro.stefanon@uv.es}

\author[0009-0002-2209-4813]{Edgar P. Vidal}
\affiliation{Department of Physics and Astronomy, Tufts University, 574 Boston Avenue, Suite 304, Medford, MA 02155, USA}
\email{edgar.vidal@tufts.edu} 

\author[0000-0002-4201-7367]{Chris J. Willott}
\affiliation{National Research Council of Canada, Herzberg Astronomy \& Astrophysics Research Centre, 5071 West Saanich Road, Victoria, BC, V9E 2E7, Canada}
\email{chris.willott@nrc.ca}


\author[0000-0002-0243-6575]{Jacqueline Antwi-Danso}
\thanks{Dunlap Fellow}
\affiliation{David A. Dunlap Department of Astronomy \& Astrophysics, University of Toronto, 50 St. George Street, Toronto, ON M5S 3H4, Canada}
\affiliation{Department of Astronomy, University of Massachusetts, Amherst, MA 01003, USA}
\email{j.antwidanso@utoronto.ca}

\author[0000-0001-5063-8254]{Rachel Bezanson}
\affiliation{Department of Physics and Astronomy and PITT PACC, University of Pittsburgh, Pittsburgh, PA 15260, USA}
\email{rachel.bezanson@pitt.edu}

\author[0000-0003-3382-1051]{Lais Borbolato}
\affiliation{Universidade de S\~ao Paulo, Instituto de Astronomia, Geof\'isica e Ci\^encias Atmosf\'ericas, Departamento de Astronomia, \\ SP 05508-090, S\~ao Paulo, Brasil}
\affiliation{Department of Physics and Astronomy, York University, 4700 Keele St., Toronto, Ontario, M3J 1P3, Canada}
\email{laisborbolato@usp.br}

\author[0000-0002-1109-1919]{Robert Feldmann}
\affiliation{Department of Astrophysics, University of Zurich, Zurich CH-8057, Switzerland}
\email{robert.feldmann@uzh.ch}

\author[0000-0001-6003-0541]{Ben Forrest}
\affiliation{Department for Astrophysical \& Planetary Science, University of Colorado, Boulder, CO 80309, USA}
\affiliation{Department of Physics \& Astronomy, University of California, Davis, One Shields Ave, Davis, CA 95616, USA}
\email{ben.forrest@colorado.edu}

\author[0000-0002-5612-3427]{Jenny E. Greene}
\affiliation{Department of Astrophysical Sciences, Princeton University, 4 Ivy Lane, Princeton, NJ 08544, USA}
\email{jgreene@astro.princeton.edu}

\author[0000-0001-9298-3523]{Kartheik G. Iyer}
\thanks{NHFP Hubble Fellow}
\affiliation{Columbia Astrophysics Laboratory, Columbia University, 550 West 120th Street, New York, NY 10027, USA}
\email{kgi2103@columbia.edu}

\author[0000-0002-3101-8348]{Jamie Lin}
\affiliation{Department of Physics and Astronomy, Tufts University, 574 Boston Avenue, Suite 304, Medford, MA 02155, USA}
\email{jamie.lin@tufts.edu}

\author[0000-0002-2446-8770]{Ian McConachie}
\affiliation{Observatories of the Carnegie Institution for Science, 813 Santa Barbara Street, Pasadena, CA 91101, USA}
\email{imcconachie@carnegiescience.edu}

\author[orcid=0000-0003-2804-0648]{Themiya~Nanayakkara}
\affiliation{Sydney Institute for Astronomy, School of Physics A28, The University of Sydney, NSW 2006, Australia.}
\email{themiya.nanayakkara@sydney.edu.au}

\author[]{Ga\"el Noirot}
\affiliation{Space Telescope Science Institute, 3700 San Martin Drive, Baltimore, Maryland 21218, USA.}
\email{gnoirot@stsci.edu}

\author[0000-0002-9651-5716]{Richard Pan}
\affiliation{Department of Physics and Astronomy, Tufts University, 574 Boston Avenue, Suite 304, Medford, MA 02155, USA}
\email{richard.pan@tufts.edu}

\author[orcid=0009-0009-4283-3311]{Kesha A. Patel}
\affiliation{Department of Physics and Astronomy, Tufts University, 574 Boston Avenue, Suite 304, Medford, MA 02155, USA}
\email{kesha.patel@tufts.edu}

\author[0009-0001-8728-6894]{Veronica Pratt}
\affiliation{Department of Physics and Astronomy, Tufts University, 574 Boston Avenue, Suite 304, Medford, MA 02155, USA}
\email{veronica.pratt@tufts.edu}

\author[0000-0003-4075-7393]{David J. Setton}\thanks{NHFP Hubble Fellow}
\affiliation{The William H. Miller III Department of Physics and Astronomy, The Johns Hopkins University, Baltimore, MD 21218, USA}
\email{davidsetton@jhu.edu}

\author[orcid=0000-0002-5027-0135]{Arjen~van~der~Wel}
\affiliation{Department of Physics and Astronomy, Ghent University, Proeftuinstraat 86, N3 - 9000 Ghent, Belgium}
\email{arjen.vanderwel@ugent.be}

\author[0000-0001-9269-5046]{Bingjie Wang}
\thanks{NHFP Hubble Fellow}
\affiliation{Department of Astrophysical Sciences, Princeton University, Princeton, NJ 08544, USA}
\email{bjwang@princeton.edu}

\author[0000-0001-7160-3632]{Katherine E. Whitaker}
\affiliation{Cosmic Dawn Center (DAWN), Copenhagen, Denmark}
\affiliation{Department of Astronomy, University of Massachusetts, Amherst, MA 01003, USA}
\email{kwhitaker@astro.umass.edu}

\author[0000-0002-1163-7790]{Kumail Zaidi}
\affiliation{HEP Division, Argonne National Laboratory, 9700 South Cass Avenue, Lemont, IL 60439, USA}
\email{kzaidi@anl.gov}

\author[0000-0001-6454-1699]{Yunchong Zhang} 
\affiliation{Department of Physics and Astronomy and PITT PACC, University of Pittsburgh, Pittsburgh, PA 15260, USA}
\email{yuz369@pitt.edu}

\begin{abstract}
We present \qgcos\ and \qguds, two newly-discovered massive ($M_\star>10^{10}\,M_\odot$) quiescent galaxies (MQGs) at photometric redshifts $z\simeq6.3$ and $6.1$ respectively, found with MINERVA James Webb Space Telescope (JWST) medium-band imaging. Their strong Balmer breaks and low recent star formation rates suggest that they largely stopped forming stars $\sim100\text{--}300\,\mathrm{Myr}$ prior to their epochs of observation. Their inferred star formation histories place much of their mass growth at $z>8$--10, and plausibly connect the evolutionary histories of these two galaxies to some of the most luminous and highest redshift UV-bright galaxies known at cosmic dawn via their inferred past UV luminosities. Similarly, the inferred star formation histories permit similar plausible connections to the highest-redshift known spectroscopically confirmed quiescent galaxy RUBIES-UDS-QG-z7 via their inferred past Balmer break strengths. The connection to \qgseven\ is especially close for \qgcos, whose reconstructed Balmer break strength history passes within $\sim1\sigma$ of a RUBIES-UDS-QG-z7-like phase before developing the stronger break seen at $z\sim6$. Together with RUBIES-UDS-QG-z7, these discoveries triple the number of robust MQGs in our observed fields across $6\leq z<8$, corresponding to a number density of $n = 1.39^{+1.48}_{-0.97} \times 10^{-6}\,\mathrm{cMpc}^{-3}$, which remains $\sim100$ times higher than some simulations predict at this epoch. Yet, both of these galaxies were missed as $z\sim6$ MQGs by previous broad-band only searches, demonstrating the power of the new medium band spectral coverage. Our analysis provides compounding evidence for a population of MQGs within the Epoch of Reionization, whose abundance remains difficult for galaxy formation models to reproduce. 

\end{abstract}


\section{Introduction}\label{sec:intro}

The discovery of luminous galaxies at $z\sim10$--14 with JWST has revealed that star formation was already underway within the first few hundred million years after the Big Bang \citep{Bunker2023,Castellano2024,Carniani2024,Naidu2026}. Equally remarkable is the discovery of massive quiescent galaxies (MQGs; $M_\star>10^{10}\,M_\odot$) at $z>6$, demonstrating that some galaxies had already assembled substantial stellar masses and quenched their star formation within the Universe's first billion years \citep{Weibel2025, Onoue2025}. Together, these discoveries challenge our understanding of the timescales of early galaxy formation and evolution \citep[e.g.,][]{Yung2024,deGraaff2025}. The rapid stellar mass assembly required to produce these MQGs suggests that their progenitors may have undergone intense episodes of star formation, potentially making them exceptionally luminous at earlier epochs \citep[e.g.,][]{deGraaff2025,Weibel2025}. This raises the intriguing possibility that MQGs at $z>6$ are some of the evolutionary descendants of the luminous galaxies observed at $z\sim10$--14. Establishing such a connection, however, requires accurately reconstructing the rapid stellar mass growth and subsequent quenching of these systems \citep{SomervilleDave2015}.

Spectroscopy of quiescent galaxies at $z\simeq4$--5 already points to vigorous star formation at much earlier times than previously assumed prior to the launch of JWST \citep{Carnall2023,deGraaff2025, UrbanoStawinski24}, and the discovery of \qgseven\ at $z\simeq7.3$ shows that massive galaxies could quench during reionization \citep{Weibel2025}. Even this single object implied an abundance more than two orders of magnitude above the FLARES simulated prediction \citep{Lovell2023FLARES, Weibel2025}. Simulations can produce galaxies that grow and quench this early, but the predicted number densities in these simulations can differ significantly with respect to each other and also from observational measurements \citep{Lovell2023FLARES,Lagos2025,Turner2026, ChandroGomez2026}. 

While the existence of RUBIES-UDS-QG-z7 indicates the presence of serious tension between observations and theoretical predictions, it is insufficient to quantitatively assess the confidence levels of the disagreement. However, systematic searches for quiescent galaxies at $z \gtrsim6$ using JWST data have been largely limited to the use of broad-band imaging, which can miss or mischaracterize galaxies \citep{Muzzin2025, Sarrouh_2024}. Medium-band (MB) JWST imaging provides a way to find rare quiescent galaxies at high redshifts. 

The additional MB filters can sample the Balmer break and the rest-frame ultraviolet (UV) to the optical continuum, which can distinguish evolved stellar populations from other stellar populations with similar broad band colors (e.g. emission-line galaxies) \citep{RB24,Wang2024,Suess2024,Muzzin2025}. Indeed, observations of Balmer break galaxies (BBGs) in the early universe, such as ``The Sleeper'' at $z\sim6$, are already demonstrating the advantages of the MBs \citep{AntwiDanso2025Sleeper} to find and characterize such systems. Once such galaxies are found, the properties derived from their inferred SFHs can be compared with those of the luminous galaxies observed directly at cosmic dawn \citep{AntwiDanso2025Sleeper, McConachie2026Ruins}.

In this Letter, we present \qgcos\ and \qguds, two newly-discovered MQGs at $z \sim 6$ identified photometrically with the \textit{Mediumband Imaging with NIRCam to Explore ReVolutionary Astrophysics} (MINERVA) observations of the PRIMER--COSMOS and PRIMER--UDS fields \citep{Muzzin2025}. We examine their inferred stellar populations and star formation histories (SFHs) to place their evolutionary histories into context with other extreme galaxies, testing whether they could be plausible descendants of \qgseven\ and $z\sim10$--14 spectroscopically confirmed UV-bright galaxies. We also use the enlarged sample to revisit the number-density tension at $z\sim6$--8. Unless otherwise noted, throughout this work we adopt a \citet{Chabrier2003} initial mass function (IMF), WMAP9 cosmology \citep{Hinshaw2013} with $H_0=69.32\,\mathrm{km\,s^{-1}\,Mpc^{-1}}$, $\Omega_M=0.2865$, and $\Omega_\Lambda=0.7135$, and AB magnitudes \citep{Oke1974}.

\section{Data}\label{sec:data}

We use internal versions of the MINERVA mosaics and catalogs, which incorporate JWST/NIRCam broad-band observations from PRIMER \citep{Dunlop2021}, Hubble Space Telescope (HST) WFC3/IR and ACS/WFC imaging from CANDELS \citep{Grogin2011,Koekemoer2011}, and overlapping public JWST and HST observations from programs including 3D-HST \citep{3DHST}, UVCANDELS \citep{Wang2025UVCANDELS}, COSMOS-Web \citep{Casey_2023}, and COSMOS-3D \citep{c3d_prop}. The MINERVA data may be obtained from the MAST archive at \dataset[doi:10.17909/cg7r-tq15]{https://doi.org/10.17909/cg7r-tq15}. We also include additional publicly available observations from the Dawn JWST Archive (DJA)\footnote{\url{https://dawn-cph.github.io/dja/}}. A complete list of contributing programs is available in \citet{Muzzin2025} -- and will be further detailed in L.~Robbins et al. (in prep.) and in S.~E.~Cutler et al. (in prep.). Across much of COSMOS and UDS, the JWST/NIRCam imaging spans F090W to F460M and provides full coverage in nine medium bands, eight of which are supplied by MINERVA. In EGS, the combined observations from CEERS \citep{Bagley2023,Finkelstein2025,Cox2026}, MINERVA, and SPAM \citep{SPAM}, together with F090W and F470N imaging from JWST GO program 2234 (PI E.~Bañados), provide coverage in every NIRCam broad and medium band from F070W to F480M. The medium bands fill gaps between the ancillary broad bands and provide finer sampling of the continuum around the Balmer break \citep{Suess2024,Wang2024,AntwiDanso2025Sleeper,Muzzin2025,Sarrouh_2024}. HST ACS and WFC3 imaging provides optical and additional near-infrared coverage. Overlapping MIRI observations from MINERVA, PRIMER, CEERS, and COSMOS-3D, with additional coverage from MEGA \citep{Backhaus2025}, extend our photometric coverage into the mid-infrared.

The imaging reduction is described briefly in \citet{Cutler_2026}, and further details of the HST/NIRCam reduction will also be presented in L.~Robbins et al. (in prep.). The MIRI reduction will be presented separately by N.~S.~Martis et al. (in prep.). Our HST/NIRCam mosaics are homogeneously drizzled to a pixel scale of \arc{0.04} $\rm pixel^{-1}$. Our MIRI mosaics are homogeneously resampled to \arc{0.08} $\rm pixel^{-1}$ on a grid defined by a $2\times2$ block average of the HST/NIRCam grid.

We use \textsc{Aperpy-2}\footnote{\url{https://github.com/astrowhit/aperpy/tree/aperpy-2}} for the UDS and EGS NIRCam and HST photometry (internal versions n3.0\_v1.2 and n2.0\_v1.3, respectively), building on the methods of \citet{Weaver2024,Cutler2024}, and a functionally identical pipeline for COSMOS (internal version n3.0\_v1.0). Details of the UDS, EGS and COSMOS catalogs will appear in S.~E.~Cutler et al. (in prep.). Throughout this paper, HST and NIRCam photometry is measured on imaging that is PSF-matched to F444W using \textsc{Pypher} \citep{Boucaud2016} for UDS and EGS, and \textsc{photutils} \citep{photutils2025} for COSMOS -- which we verify has negligible differences. Following \citet{Labbe2003}, the fiducial MINERVA catalogs use ``super'' apertures to measure integrated galaxy colors \citep{Cutler_2026}. We choose each source's color aperture from its isophotal area and correct the aperture flux to total using its Kron radius \citep{Kron1980} and the PSF curve of growth.

Following \citet{Cutler_2026}, MIRI fluxes are measured for the NIRCam-detected sources (Y.~Asada et al., in prep.). For each NIRCam source with MIRI coverage, we measure the F444W$-$MIRI color with the same fixed aperture on the MIRI image and also on an F444W image which is PSF-matched to the MIRI resolution. For each MIRI band, we use these F444W$-$MIRI colors in the fixed apertures in tandem with the total F444W fluxes from the ``super'' aperture catalog to calculate the total MIRI flux for each source \citep[see also][for a similar approach]{Quadri2007AJ}.

\section{Analysis}\label{sec:analysis}

\subsection{Selection of MQGs at $z\gtrsim6$}\label{sec:selection}

To search for massive quiescent galaxies, we performed \densebasis \citep{iyer_2019} spectral energy distribution (SED) fitting, utilizing the MINERVA HST+NIRCam ``super'' photometry in the UDS, COSMOS and EGS legacy extragalactic fields. Our \densebasis\ fitting was performed using models constructed with Flexible Stellar Population Synthesis \citep[FSPS;][]{fsps2009,fsps2010a,fsps2010b}, MIST isochrones \citep{mist2016a,mist2016b}, the MILES stellar library \citep{miles2006} and nebular line and continuum
emission using the FSPS implementation of \citet{Byler2017}, which is based
on photoionization grids computed with \textsc{Cloudy} \citep{Ferland2013}. A full description of our \densebasis fitting priors/design is shown in Appendix~\ref{app:db}. \densebasis allows for the use of a physical stellar population synthesis (SPS) model with a flexible parameterization of the SFH, and since it is pre-gridded via random sampling of the prior space, it is suitable for large catalogs such as ours \citep{iyer_2019}. 

To identify massive quiescent galaxies, we started from a parent sample comprised of sources with full ``base'' NIRCam coverage and usable photometry, which was used to calculate the total effective area ($457.1\,\mathrm{arcmin}^{2}$) for the number density measurements. Here, ``base'' coverage refers to selecting sources with positive and finite mosaic weights in the 16 major NIRCam filters that are available -- specifically the 8 MINERVA MB filters as well as the 8 existing major ancillary filters (F090W, F115W, F150W, F200W, F277W, F356W, F410M and F444W). These initial ``base'' coverage cuts are designed to select galaxies that have the full complement of major filters available to ensure robust inferred physical properties. We then applied the following criteria:

\vspace{-0.15cm}
\begin{itemize}
  \item $\mathrm{F444W} < 27.4 \ \mathrm{AB}$
  \vspace{-0.15cm}
  \item $\log_{10}(M_\star/M_\odot) > 10$
  \vspace{-0.15cm}
  \item $z_{\mathrm{phot}} \geq 6$
  \vspace{-0.15cm}
  \item $\mathrm{median}\!\left[\log_{10}\!\left(\mathrm{sSFR}/\mathrm{yr}^{-1}\right)\right] < -10$
  \vspace{-0.15cm}
  \item $\chi^2_{\mathrm{bf}} \ / \ N_{\mathrm{dof}} < 2$
  \vspace{-0.15cm}
\end{itemize}

\vspace{0.1cm}
where $z_{\mathrm{phot}}$ is the posterior median redshift from \densebasis, $\chi^2_{bf}$ is the $\chi^2$ of the best-fitting \densebasis\ template, and $N_{dof}$ is the number of degrees of freedom for each source. $N_{dof}$ is defined as $N_{dof} = N_{\mathrm{bands}} - N_{\mathrm{param}}$, where $N_{\mathrm{param}}$ is the number of free parameters in our \densebasis\ model (see Appendix~\ref{app:db} for more details) and $N_{\mathrm{bands}}$ is the number of bands used to fit each source. The selection in reduced $\chi^2$ is designed to remove poor \densebasis\ fits, since we are interested in selecting robust QG candidates. We adopt the cut in instantaneous specific star formation rate (sSFR) of $\mathrm{median}\!\left[\log_{10}\!\left(\mathrm{sSFR}/\mathrm{yr}^{-1}\right)\right] < -10$ as our galaxy quiescence criterion for a consistent comparison of our sample with simulations (and other observations) in Section~\ref{sec:number_density}. The spectroscopically confirmed QG \qgseven\ is the only additional object recovered by our \densebasis\ fitting and selection criteria. The F444W magnitude threshold corresponds to our estimated 90\% flux-completeness limit in UDS, determined by fitting a power law to the bright end of the F444W number-count distribution and identifying the magnitude at which the observed counts fall to 90\% of the extrapolated relation. For consistency, we adopt this limit across all three fields, noting that COSMOS and EGS have deeper F444W imaging than UDS. 

One worry when selecting quiescent galaxies at this high redshift is accidentally selecting ``little red dots'' (LRDs). To identify potential LRD contaminants, we independently fit the effective UV and optical broadband slopes using the redshift-dependent filter combinations of \citet{Kocevski2025}, adopting again the posterior median redshift from \densebasis\ as our photometric redshift. Following \citet{Kocevski2025}, we model the UV and optical slopes as power-laws of the form $f_\lambda\propto\lambda^\beta$. We sample the slope and normalization with \textsc{emcee} \citep{ForemanMackey2013}, adopting a Gaussian likelihood (\(\mathcal{L}\propto\exp(-\chi^2/2)\)). We adopt a flat prior on the slopes over \(-10<\beta<10\) and fit the normalization as a free parameter (requiring only that the normalization is positive). For the sampling, we use 32 walkers, and discard 500 burn-in steps. For converged fits, we characterize each slope by its posterior median and central 68\% credible interval, and failed/non-converged fits are not flagged as LRDs. We choose to adopt a conservative approach in our QG selection -- and flag/remove potential LRD contaminants whenever the 68\% credible intervals for the UV and optical slopes overlap the corresponding \citet{Kocevski2025} slope selections. Specifically, we apply:

\vspace{-0.15cm}
\begin{itemize}
    \item $\beta_{\mathrm{UV},84} > -2.8$ and
    $\beta_{\mathrm{UV},16} < -0.37$
    \vspace{-0.15cm}
    \item $\beta_{\mathrm{opt},84} > 0$
    \vspace{-0.15cm}
\end{itemize}
where numerical subscripts denote the posterior percentiles on the fitted UV and optical slopes.

\begin{figure*}[ht!]
  \centering
  \includegraphics[width=2\columnwidth]{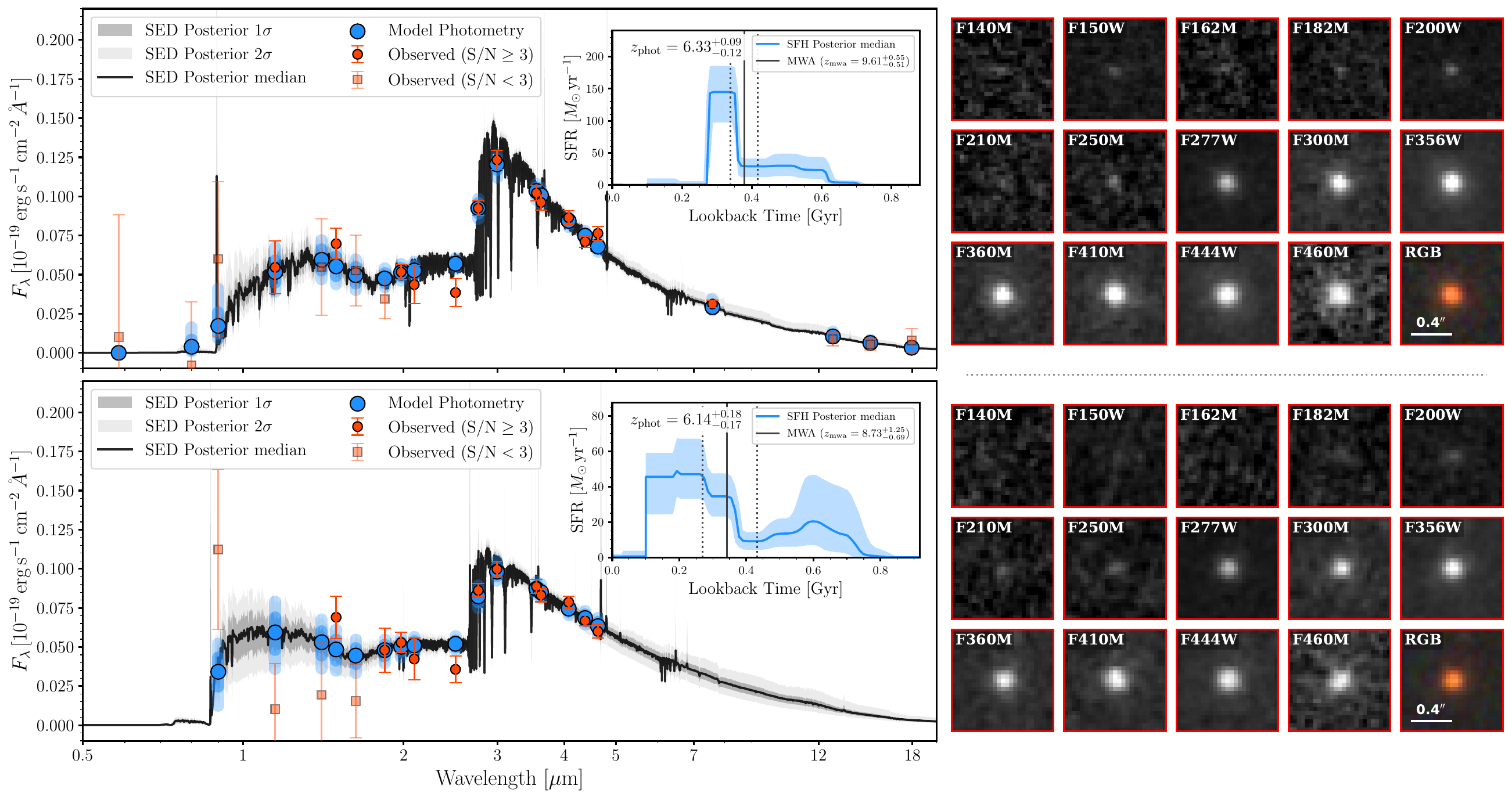}
  \caption{Inferred SEDs and SFHs of \qgcos\ (top) and \qguds\ (bottom) from our \prosb\ fitting, plotted using 1000 models randomly sampled from the posteriors of each fit. Red points show the observed photometry and errors. Blue points show the model photometry and its median, with the $1\sigma$ and $2\sigma$ ranges shaded. Black curves and gray shading give the posterior median, $1\sigma$ and $2\sigma$ ranges of the posterior SEDs at each wavelength after shifting each sampled template from the fit to the posterior-median redshift. Insets show the median SFHs and $1\sigma$ ranges, with solid and dotted lines marking the mass-weighted ages and their $1\sigma$ uncertainties. Cutouts are \arc{1} on a side, and are made from the non-PSF-matched mosaics at a scale of \arc{0.04} $\rm pixel^{-1}$ (see Section~\ref{sec:data}). The RGB composites on the right are constructed from a stack of all 16 PRIMER and MINERVA NIRCam filters. A \arc{0.4} scale bar is shown in the RGB cutouts for reference. We note that for both galaxies, the Balmer break can be clearly observed as a brightness difference between F250M and F300M.}
  \vspace{-0.3cm}
  \label{fig:seds}
\end{figure*}

After applying the sample selection criteria and LRD removal, this search identified two previously unknown exceptionally massive ($M_\star>10^{10}\,M_\odot$) quiescent galaxies at $z\gtrsim 6$, one in the COSMOS and the other in the UDS field -- \qgcos\ and \qguds, respectively. Both of these objects are much brighter than the F444W magnitude 90\% completeness limit, with total magnitudes in our ``super'' catalogs of $m_{F444W}=$ 24.67 for \qgcos\ and 24.83 AB for \qguds. The observed SEDs of \qgcos\ and \qguds\ are shown in Figure~\ref{fig:seds}, along with the cutouts in the NIRCam broad- and medium-bands. As shown in Figure~\ref{fig:seds}, both objects present very strong and sharp Balmer breaks in their SEDs, enabling very precise and accurate photometric redshift measurements. Their suppressed rest-frame UV emission and their strong Balmer breaks provide robust evidence for their quiescent nature.

\subsection{\pros\ Modeling}\label{sec:prosb}
For a more detailed analysis, we fit the observed SEDs of  \qgcos\ and \qguds\ with \pros\ \citep{prospector2021}. Similar to \densebasis, our \pros\ modeling also makes use of FSPS models with MIST \citep{mist2016a,mist2016b} isochrones and \textsc{Cloudy}-based nebular line and continuum emission models, but instead makes use of the C3K stellar library \citep{Fumagalli2016,2019ConroyC3K}, which permits a wider range of stellar metallicities in our fits. We note that our detailed \prosb\ fitting does not include the HST WFC3/IR photometry, with the wavelengths sampled by the HST WFC3/IR filters already well-sampled by the JWST NIRCam broad- and medium-band filters. Since \qgcos\ and \qguds\ are small on-sky and physically compact (see \ref{app:morph} for a detailed analysis), for our detailed \pros\ modeling we instead adopt a smaller fixed aperture of D=\arc{0.32}, corrected to total in the same manner as the ``super'' photometry, in order to maximize the signal-to-noise ratio (SNR), especially in the rest-frame ultraviolet (UV) (Section~\ref{sec:prosb}). The joint \prosb\ priors link redshift, stellar mass, metallicity, and SFH based on physical observations of galaxy evolution \citep{Wang_2023}. We parameterize dust attenuation with the \citet{Kriek_2013} model, allowing the slope of the attenuation curve and the relative attenuation of young and older stars to vary, as in the \citet{Wang_2023} \prosb\ model.

We adopt the continuity SFH parameterization \citep{Leja_2019} with the mass- and redshift-dependent treatment of \prosb\ \citep{Wang_2023}. We use 11 lookback-time bins: 0--30 and 30--100\,Myr, followed by nine equal-width bins in time extending to the Big Bang at each sampled redshift in order to give our SFH parameterization adequate time resolution for both young and old stellar populations. We note that the detailed shapes of the inferred SFHs and posterior physical properties can depend in part on the adopted priors, particularly when only fitting photometry \citep[e.g.,][]{Leja_2019, Pacifici2023}. This intricate dependence is why we carefully chose the empirically-motivated priors contained within our \prosb\ model, so that in the absence of significant constraints from the data (evidence), a reasonable posterior is returned. To account for any potential systematic uncertainties in both the \prosb\ templates and the observed photometry, we opt to apply a minimum error floor of 5\% imposed on the observed photometry \citep[see, e.g.,][]{Cutler_2026, UncoverSPS}. Our model samples the posterior dynamically with \textsc{dynesty} \citep{Speagle2020}. See Table~\ref{tab:prospector_beta_priors} for a full description of the free parameters and priors in our model.

\begin{deluxetable*}{lccc}[t]
    \tabletypesize{\small}
    \setlength{\tabcolsep}{8pt}
    \renewcommand{\arraystretch}{1.10}
    \tablewidth{\textwidth}
    \tablecaption{Source positions and \prosb-inferred properties.\label{tab:physical_properties}}
    \tablehead{
        \colhead{Parameter} & \colhead{\qgseven} &
        \colhead{\qguds} & \colhead{\qgcos}
    }
    \startdata
        R.A. [deg] & $34.429618$ & $ 34.508456$ & $150.202221$ \\
        Decl. [deg] & $-5.112296$ & $-5.199438$ & $+2.463546$ \\
        $z$
        & $7.2718$ (fixed)
        & $6.14^{+0.18}_{-0.17}$
        & $6.33^{+0.09}_{-0.12}$ \\
        $\log_{10}(M_\star/M_\odot)$
        & $10.16^{+0.06}_{-0.06}$
        & $10.12^{+0.06}_{-0.05}$
        & $10.18^{+0.03}_{-0.03}$ \\
        $\mathrm{SFR}_{10}$ [$M_\odot\,\mathrm{yr}^{-1}$]
        & $5.52^{+8.44}_{-4.67}$
        & $0.34^{+1.53}_{-0.32}$
        & $0.45^{+1.62}_{-0.41}$ \\
        $\mathrm{SFR}_{100}$ [$M_\odot\,\mathrm{yr}^{-1}$]
        & $23.76^{+26.07}_{-12.21}$
        & $0.50^{+3.00}_{-0.46}$
        & $0.24^{+0.95}_{-0.22}$ \\
        $\log_{10}(\mathrm{sSFR}_{10}/\mathrm{yr}^{-1})$
        & $-9.42^{+0.40}_{-0.79}$
        & $-10.56^{+0.72}_{-1.14}$
        & $-10.50^{+0.67}_{-0.97}$ \\
        $\log_{10}(\mathrm{sSFR}_{100}/\mathrm{yr}^{-1})$
        & $-8.78^{+0.37}_{-0.34}$
        & $-10.38^{+0.81}_{-1.20}$
        & $-10.79^{+0.70}_{-0.98}$ \\
        $A_V$ [mag]
        & $0.29^{+0.14}_{-0.10}$
        & $0.55^{+0.12}_{-0.10}$
        & $0.12^{+0.08}_{-0.04}$ \\
        Mass-weighted age [Gyr]
        & $0.22^{+0.05}_{-0.06}$
        & $0.34^{+0.09}_{-0.07}$
        & $0.38^{+0.04}_{-0.04}$ \\
        $z_{\mathrm{MWA}}$
        & $9.50^{+0.74}_{-0.70}$
        & $8.73^{+1.25}_{-0.69}$
        & $9.61^{+0.55}_{-0.51}$ \\
        $D_B$
        & $2.34^{+0.09}_{-0.10}$
        & $2.82^{+0.12}_{-0.11}$
        & $3.21^{+0.08}_{-0.13}$ \\
        $D_{B,\mathrm{dr}}$
        & $2.03^{+0.16}_{-0.18}$
        & $2.39^{+0.10}_{-0.15}$
        & $3.00^{+0.13}_{-0.26}$ \\
        $\log_{10}(Z/Z_\odot)$
        & $-0.53^{+0.41}_{-0.29}$
        & $-0.82^{+0.33}_{-0.30}$
        & $-0.03^{+0.09}_{-0.10}$ \\
    \enddata
    \tablecomments{Positions represent MINERVA catalog coordinates in decimal degrees. All fitted quantities are from our \prosb\ models and are reported as posterior medians with lower and upper bounds at the 16th and 84th percentiles. Subscripts on SFR and sSFR give the averaging interval in Myr. The redshift for \qgseven\ is fixed to the spectroscopic value via application of a very narrow flat prior in redshift of $z = 7.2718 \pm 0.0015$ (see Section~\ref{sec:analysis} and Appendix~\ref{sec:priors}).}
    \vspace{-1.3cm}
\end{deluxetable*}

For a self-consistent comparison of our two newly-discovered MQGs with \qgseven, we also fit our photometry of \qgseven\ in the same D=\arc{0.32} color-aperture with the same \prosb\ model, with the lone exception of fixing its redshift to the known spectroscopic value adopted in the MINERVA catalog ($z_{\mathrm{spec}} = 7.2718$), which is cross-matched from the public \textsc{v4.4} DJA/NIRSpec catalog \citep{BrammerValentino2025DJA44}. Table~\ref{tab:physical_properties} gives the positions of all three galaxies and reports their fitted properties as posterior medians and $1\sigma$ ranges, including SFRs and sSFRs averaged over the last 10 and 100\,Myr (note that in this case, the 10-Myr rate is set by the youngest SFH bin).

Since the MBs provide well-sampled SEDs, particularly around the rest-frame optical break, we utilize the \prosb\ modeling to produce a posterior for the strength of the Balmer break, as defined in \citet{RB24}: $D_B=F_{\nu,4225}/F_{\nu,3565}$. The strength of the Balmer break is also corrected for dust-reddening effects within the SED modeling for each template prior to the construction of the posteriors \citep[see, e.g.,][]{Cutler_2026}. This dust-corrected (or ``de-reddened'') Balmer break strength ($D_{B,dr}$) is a unique quantity, which is especially sensitive to the age of a galaxy's underlying stellar population \citep{RB24}. We calculate the rest-frame UV absolute magnitude, $M_{\rm UV}$, from the mean spectral luminosity density, $L_\nu$, of the model SED over $1450$--$1550\,\text{\AA}$ in the rest-frame, following the commonly adopted $1500\,\text{\AA}$ UV continuum definition \citep[see, e.g.,][]{Yamanaka2019,Jung2020,Donnan2023,Finkelstein2024}.

We calculate the mass-weighted ages (MWA) from the inferred SFHs and convert those ages to their corresponding redshifts, which defines $z_{\mathrm{MWA}}$, and which we adopt as a characteristic formation redshift for the galaxy. We also utilize the inferred SFHs to reconstruct the ``histories'' of stellar mass, UV luminosity, and Balmer-break strength. These three histories and their respective uncertainties were calculated by truncating our inferred SFHs at earlier lookback times of increasing amounts, and evaluating each truncated SFH within our \prosb\ model for 1000 randomly sampled models drawn from the posterior of the fits. Then, the running median, 16th and 84th percentiles across the 1000 sampled models were calculated at each sampled lookback time, after interpolating all 1000 models onto a common time grid. We note that for each sample of the posterior that is evolved backwards in time, all of the other physical properties corresponding to the sampled SFH (e.g. dust attenuation, metallicity, etc.) are held constant. 

\section{Results}\label{sec:results}

The observed SEDs of \qgcos\ and \qguds, along with the model SEDs inferred with \prosb, are shown in Figure~\ref{fig:seds}. The insets of Figure~\ref{fig:seds} present the inferred SFHs of \qgcos\ and \qguds. The Balmer breaks stand out clearly in both the observed and modeled SEDs of \qgcos\ and \qguds. At their fitted photometric redshifts of $z\simeq6.33$ and $6.14$, F250M and F300M fall on either side of the break, while the filters from F360M through F460M trace the redward continuum light. We can therefore follow the change in brightness across several filters rather than infer a Balmer break from a small number of broadband filters (see also the cutouts in the 14 NIRCam filters shown in Fig.~\ref{fig:seds}). The near- to mid-infrared coverage also constrains the older stellar light, placing the stellar mass of both galaxies above $10^{10}M_\odot$ (Table~\ref{tab:physical_properties}). \qgcos\ has the added benefit of MIRI coverage in four filters (visibly detected in F770W), which provides additional constraints on its age and dust properties.

\begin{figure*}[ht!]
    \centering
    \includegraphics[width=\textwidth]{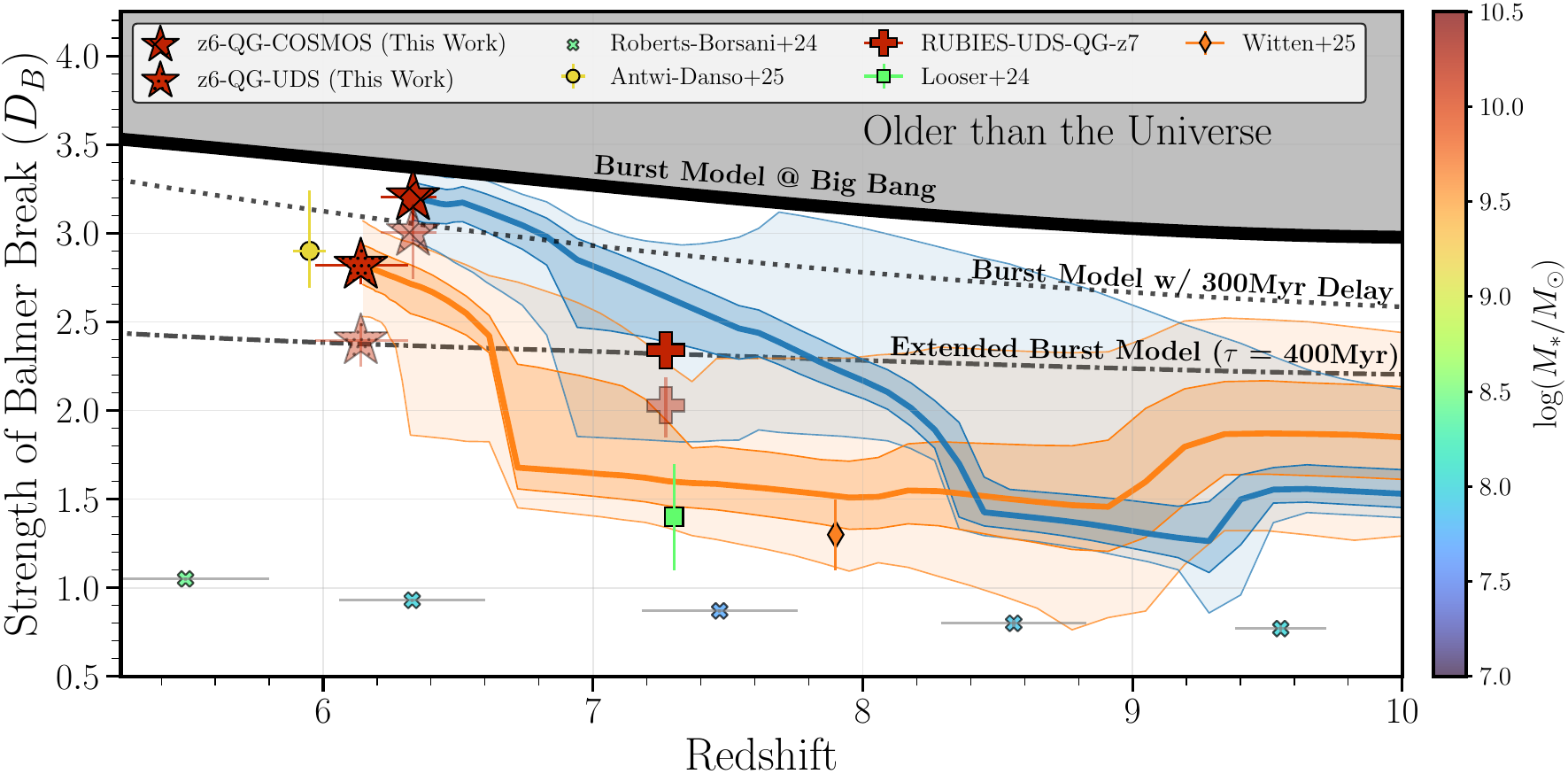}
    \caption{Balmer break strength versus redshift, color-coded by stellar mass. Reconstructed $D_B$ histories of \qgcos\ (blue) and \qguds\ (orange) with $1\sigma$ and $2\sigma$ ranges alongside galaxies observed at similar or earlier epochs. The red cross is our measurement of \qgseven\ \citep{Weibel2025} from \prosb. Measurements with high translucency are corrected for dust-reddening effects ($D_{B,dr}$). The orange diamond and lime green square show the spectroscopic $D_B$ measurements from \citet{Witten2025} for ``YD4'' and the mini-quenched galaxy identified by \citet{Looser2024}, respectively. The medium-band measurement for ``The Sleeper'' and the burst-model curves are from \citet{AntwiDanso2025Sleeper}. The points from \citet{RB24} show their tabulated Balmer-break strengths for spectra stacked in the shown redshift bins. The inferred $D_B$ history of \qgcos\ is consistent within $\sim1\sigma$ with the observed $D_B$ value of \qgseven. The inferred $D_B$ history of \qguds\ is consistent within $\sim2\sigma$ with the observed $D_B$ values of \qgseven, the mini-quenched galaxy identified by \citet{Looser2024}, and the rejuvenating galaxy ``YD4'' \citep{Witten2025} (although the latter two have significantly lower stellar masses).}
    \label{fig:dbz}
    \vspace{-0.3cm}
\end{figure*}

Both galaxies assembled an inferred $\gtrsim10^{10}M_\odot$ in stellar mass by their observed epochs. We find that \qguds\ and \qgcos\ have median $\log_{10}(\mathrm{sSFR}_{10}/\mathrm{yr}^{-1})$ values of $-10.56$ and $-10.50$, and median $\log_{10}(\mathrm{sSFR}_{100}/\mathrm{yr}^{-1})$ values of $-10.38$ and $-10.79$, respectively. These sSFR values strongly indicate very little recent star formation, and support their classification as quiescent under the $\log_{10}(\mathrm{sSFR}/\mathrm{yr}^{-1})<-10$ criterion adopted in recent JWST studies \citep[e.g.,][]{Weibel2025,Merlin2025,McConachie2026Environments,Zhang2026}. Our \prosb\ modeling of \qgseven\ finds a 100~Myr averaged sSFR value of $\log_{10}(\mathrm{sSFR}_{100}/\mathrm{yr}^{-1}) = -8.78$, whereas its more recent 10~Myr averaged value is much lower at $\log_{10}(\mathrm{sSFR}_{10}/\mathrm{yr}^{-1}) = -9.42$ and is consistent with the $\log_{10}(\mathrm{sSFR}/\mathrm{yr}^{-1})<-10$ criterion within $1\sigma$. This suggests that \qgcos\ and \qguds\ have been suppressed in their star-formation activity for much longer, as compared with \qgseven\ -- which we infer to have quenched its star-formation much more recently in its history. 

Figure~\ref{fig:dbz} shows the inferred $D_B$ values as a function of redshift ($D_B$ ``histories''), compared with observed values for a sample of other spectroscopically confirmed or MB constrained galaxies from the literature. The observed $D_B$ strength is especially strong in \qgcos\  ($D_B=3.21$) as inferred from \prosb, with most of the contribution from the Balmer break in stellar light ($D_{B,dr}=3.00$). While the observed $D_B$ strength in \qguds\ is inferred to be slightly lower ($D_B=2.82$) with a slightly larger component from dust attenuation, removing the fitted attenuation still leaves a very large contribution from the underlying stellar light ($D_{B,dr}=2.39$). Therefore, we conclude that the red colors around the rest-frame optical break region in \qgcos\ and \qguds\ both predominantly reflect evolved stars via strong Balmer breaks in their stellar populations rather than dust attenuation. Taken together with the aforementioned low recent sSFRs and the high stellar masses, the strong Balmer breaks compound the evidence that \qgcos\ and \qguds\ are massive quiescent galaxies at $z\sim6$.

Before entering their current quiescent phases, both galaxies experienced substantial star formation. Figure~\ref{fig:mah_muvh} shows the inferred stellar mass assembly histories (MAHs) in the left panel and the inferred UV magnitude histories in the right panel. Much of their stellar mass was built around $z\sim8$--10, with a pronounced burst and sharp decline in \qgcos\ and a more prolonged period of star formation in \qguds. The inferred MAHs/SFHs of both galaxies also extend to higher redshifts ($z\sim10$--16), suggesting the existence of components of the stellar populations that formed very early in cosmic history (see also the SFHs in Figure~\ref{fig:seds}). Both reconstructed MAHs overlap that of \qgseven\ (Figure~\ref{fig:mah_muvh}), placing the three galaxies in a similar mass range and formation epoch despite differences in their later activity. As is also shown in Figure~\ref{fig:mah_muvh}, the inferred MAHs are largely contained within the upper $\sim3\sigma$ envelope (grey shaded regions in Figure~\ref{fig:mah_muvh}) of the fiducial extreme value statistics (EVS) model from \citet{Lovell2023EVS}. Only the 84th-percentile bound on the MAH of \qguds\ pushes towards higher masses than the fiducial envelope, and it remains below, although close to, the ``harder'' EVS upper limit assuming a 100\% dark matter halo baryon-conversion efficiency (Fig.~\ref{fig:mah_muvh}; red shaded region). We therefore conclude, given the constraints provided by our $457.1\,\mathrm{arcmin}^{2}$ MINERVA medium-band footprint, that \qguds\ and \qgcos\ are candidates to be among the most massive galaxies expected in any comparably sized survey at these redshifts, both at their observed epochs and also at the earlier epochs probed by their reconstructed histories.

An important question for high-redshift quiescent galaxies is whether their suppressed star formation represents a long-lived transition to quiescence or a temporary lull between bursts \citep[e.g.,][]{Endsley2024,Looser2024,Looser2025}. Toy models constrained primarily by lower-mass galaxies show that extended dormant phases can occur between bursts and produce strong Balmer breaks \citep{Mitsuhashi2026,Mintz2026}. In this context, the $\sim100$\,Myr of suppression inferred for \qguds\ and the $\sim250$\,Myr interval in \qgcos\ could plausibly represent interburst lulls, although the latter would require a much more prolonged dormant phase. However, there is also evidence that the degree of ``burstiness'' in galaxy SFHs may decrease with increasing stellar mass. For example, \citet{Perry2025} find that signatures of recent bursts are more common among lower-mass systems over $z\sim1$--7, while \citet{Mitsuhashi2026} suggest that galaxies above $\log_{10}(M_\star/M_\odot)\sim9.5$--10 may exhibit smoother, less burst-dominated SFHs. Furthermore simulations (e.g. \textsc{serra}) suggest that galaxies with $M_\star\gtrsim10^9\,M_\odot$ may become less susceptible to temporary quenching by stellar feedback, as their deeper gravitational potentials allow them to retain their gas more effectively \citep{Gelli2023,Gelli2025}. Since both of our galaxies have inferred stellar masses above $\log_{10}(M_\star/M_\odot)=10$, we therefore favor both (in particular \qgcos) as having entered relatively long-lasting quiescent phases, while noting that future bursts/rejuvenation phases cannot be ruled out.

\section{Discussion}\label{sec:disc}

\subsection{From cosmic dawn to quiescence}\label{sec:evolution_conn}

\begin{figure*}[ht!]
    \centering
    \includegraphics[width=0.95\textwidth]{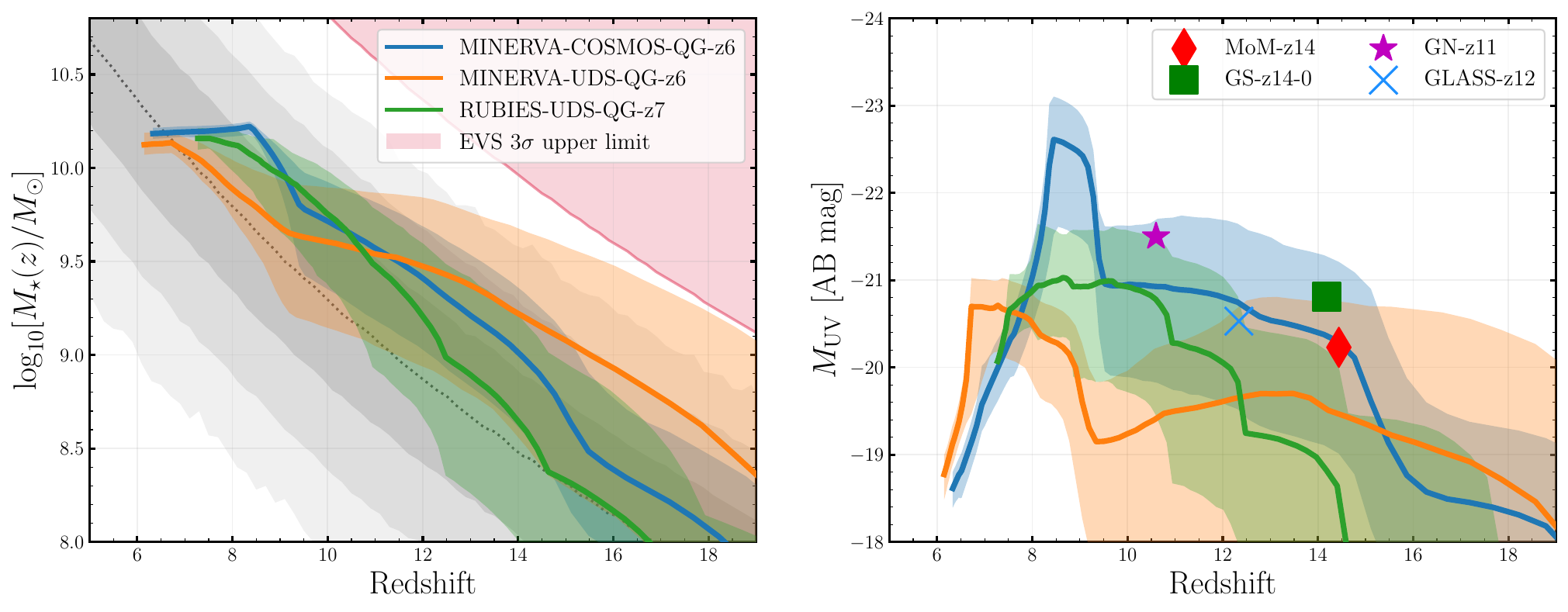}
    \caption{\textit{Left:} Stellar-mass assembly histories for \qgcos\ (blue), \qguds\ (orange), and \qgseven\ (green). The 1, 2, and 3$\sigma$ regions of the \cite{Lovell2023EVS} EVS based stellar mass limits are shown as a function of redshift for the \cite{Lovell2023EVS} fiducial model (determined with dark matter halo efficiencies drawn from a truncated log-normal distribution where $\mu=e^{-2}$ and $\sigma=1$) as the gray contours. The upper 3$\sigma$ limit determined by the \cite{Lovell2023EVS} model with 100$\%$ halo-efficiency is shaded in red. Shading (in both panels) shows the 1$\sigma$ posterior ranges. The inferred MAHs of \qguds\ and \qgcos\ overlap with that of \qgseven\ within $\sim1\sigma$ for the majority of the galaxies' histories. \textit{Right:} $M_{\mathrm{UV}}$ histories (constructed with the caveats described in Section~\ref{sec:evolution_conn}) in the same colors, compared with GN-z11 \citep{Bunker2023}, GLASS-z12 \citep{Castellano2024}, JADES-GS-z14-0 \citep{Carniani2024, Schouws2025}, and MoM-z14 \citep{Naidu2026}. The inferred UV magnitude histories of \qguds\ and \qgcos\ both overlap with the observations of MoM-z14, JADES-GS-z14-0 and GLASS-z12 within $\sim1\sigma$ at $z \gtrsim12$, and the inferred UV magnitude history of \qgcos\ also overlaps at $z~\sim11$ with the observed GN-z11 value.}  
    \label{fig:mah_muvh}
    \vspace{-0.2cm}
\end{figure*}

The similar masses and shared formation epoch make \qgcos\ and \qguds\ plausible descendants of \qgseven, the highest-redshift spectroscopically confirmed massive quiescent galaxy to-date. At the observed redshift of \qgseven -- the inferred stellar mass and Balmer break strength of \qgcos\ are especially similar to the observed values of \qgseven\ (Fig.~\ref{fig:dbz}). A \qgseven-like galaxy could therefore plausibly reach the observed state of \qgcos\ through passive evolution, with little further mass growth.

The inferred histories for \qguds\ allow for a broader range of possible evolutionary pathways, including both \qgseven-like phases (although with much lower probability; see $D_B$ panel in Fig.~\ref{fig:dbz}) and also weaker Balmer break phases, similar to the recently ``mini''-quenched galaxy of \citet{Looser2024} and the rejuvenating system of \citet{Witten2025}. Its SFH has $\sim$2 local maxima and potentially points to a less abrupt route into quiescence, reaching a similar mass without following the same path as \qgcos. However, we note that the photometric constraints on the models are somewhat weaker for \qguds, which does not have available MIRI or HST/ACS optical coverage and also has lower SNR in the rest-frame UV. The lack of evidence provided by any MIRI or HST/ACS optical filters could reasonably lead the \prosb\ modeling towards younger/dustier solutions given its rising SFH prior \citep{Wang_2023}. Furthermore, \qguds\ appears to suffer slightly from the effects of the age-metallicity degeneracy in the \prosb\ fitting, which could also be broadening the range of allowed \prosb\ solutions. This is a well-known degeneracy when fitting only photometry \citep[see, e.g.,][]{Cutler_2026} which can be seen in Figure~\ref{fig:corners} as two local maxima in the metallicity vs. mass-weighted age phase-space for \qguds. Deep continuum spectroscopy of \qguds\ would help break this age-dust-metallicity degeneracy, and bring its true SFH into clearer view.

Looking further back in cosmic time, we can also plausibly connect \qguds\ and \qgcos\ to the population of UV-bright galaxies which have been spectroscopically confirmed at cosmic dawn ($z\sim10$--14). The reconstructed UV luminosity history of \qgcos\ overlaps with the observed UV luminosities of GN-z11, GLASS-z12, JADES-GS-z14-0, and MoM-z14 \citep{Bunker2023,Castellano2024,Carniani2024,Schouws2025,Naidu2026}, making these high-z objects plausible progenitors (Fig.~\ref{fig:mah_muvh}, right panel). The median history of \qguds\ is fainter, but its inferred UV luminosities are broadly consistent within $\sim$1$\sigma$ of GLASS-z12, JADES-GS-z14-0, and MoM-z14-like progenitors. 

As mentioned in Section~\ref{sec:prosb}, both the inferred $D_B$ and $M_{\mathrm{UV}}$ histories do not account for the effects of any evolution in any other galaxy physical properties. For example, the dust attenuation, stellar metallicity, and other physical properties are held at the sampled \prosb\ value as each corresponding SFH is truncated backwards in time (see Section~\ref{sec:prosb} for more detail). In particular, we highlight that any potential evolution in dust-attenuation of stellar/nebular light can significantly alter the rest-frame UV luminosity, since the brightnesses of galaxy SEDs in the rest-frame UV are very sensitive to dust attenuation. For example, lower UV attenuation in \qguds\ or \qgcos\ at earlier epochs could significantly brighten their inferred attenuated $M_{\mathrm{UV}}(z)$ histories in the case for otherwise fixed nebular/stellar populations. Conversely, an increase in dust attenuation at higher lookback time (again at fixed nebular/stellar populations) could significantly dim $M_{\mathrm{UV}}(z)$. Modeling such evolution requires careful and intricate assumptions about dust production, growth, and destruction, as well as the evolving distribution of dust relative to the emitting populations \citep[e.g.,][]{SalimNarayanan2020,DeVis2021}. A self-consistent treatment in our modeling is therefore beyond the scope of this Letter. In addition, we note that all properties inferred from \prosb\ such as the $D_B$ and $M_{\mathrm{UV}}$ histories do not account for the effects of past merger histories. 

However, with the above caveat in mind, the mass, Balmer break, and UV magnitude histories in Figures \ref{fig:dbz} and \ref{fig:mah_muvh} together suggest plausible evolutionary pathways from UV-luminous galaxies at cosmic dawn, perhaps through \qgseven-like stages, to systems with the observed physical properties of \qguds\ and/or \qgcos\ at $z\sim6$. Of course, this is not necessarily a \textit{unique} evolutionary route for UV-luminous galaxies at cosmic dawn. For example, recent work has suggested that ``sleepers''---lower-mass galaxies with deep Balmer breaks at similar redshifts---may also be plausible descendants of the highest-redshift luminous galaxies \citep[e.g.,][]{AntwiDanso2025Sleeper}. These ``sleepers'' differ from \qguds\ and \qgcos\ in that they are not massive enough to have plausibly transitioned through a \qgseven-like phase. 

\begin{figure}[!ht]
  \centering
  \includegraphics[width=\columnwidth]{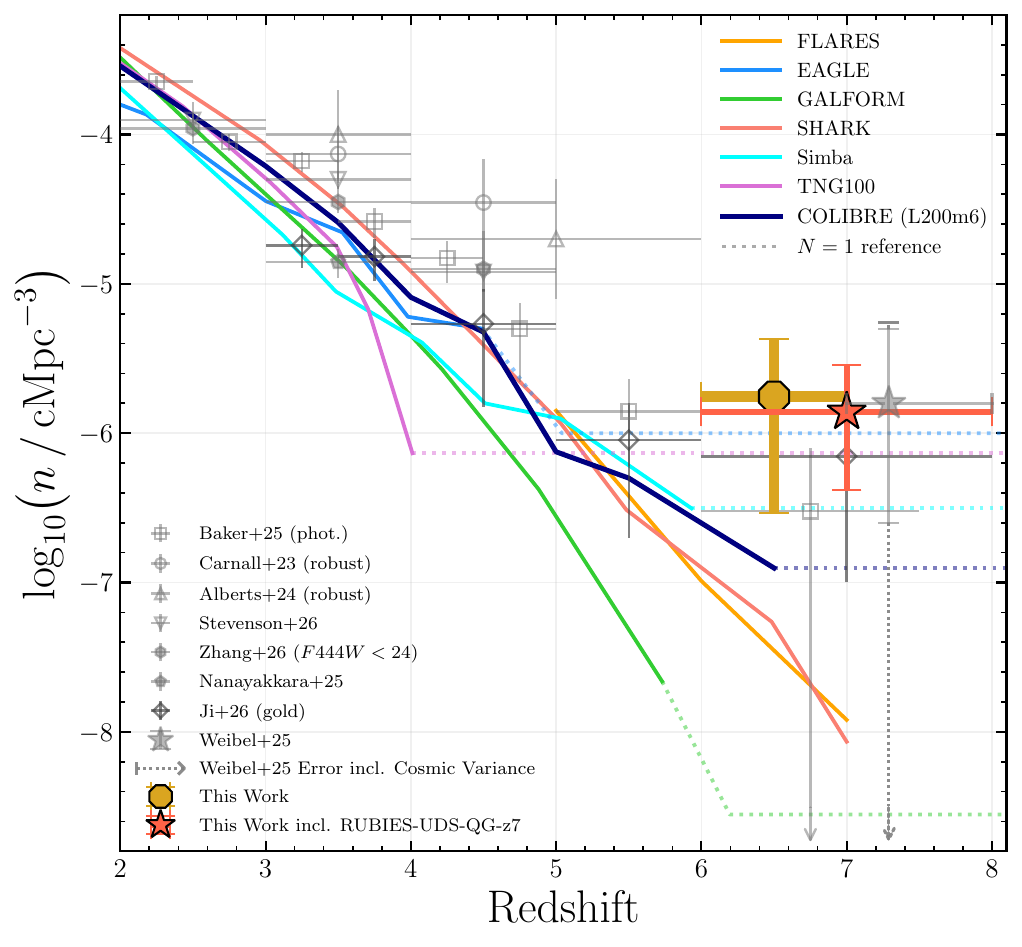}
  \caption{Comoving number densities of massive quiescent galaxies at $z>2$. The gold octagon uses \qgcos\ and \qguds\ at $6 \leq z<7$; the red star adds in \qgseven\ over $6 \leq z<8$. Their vertical error bars combine asymmetric Poisson uncertainties and cosmic variance, while horizontal bars indicate the adopted redshift intervals. Literature measurements are overplotted from \citet{Baker2025,Carnall2023Density,Alberts2023,Stevenson2026,Nanayakkara2025,Zhang2026,Weibel2025} and the gold sample of \citet{Ji2026}, using published tabulated values where available. The gray star is the published \citet{Weibel2025} estimate, for which we note that the uncertainties reported do not include a contribution from cosmic variance. The dotted vertical extensions show our recalculated uncertainties around the published \citet{Weibel2025} number density, combining the Poisson limits of \citet{Gehrels1986} with cosmic variance estimated for our effective UDS and EGS areas over $7<z<8$. The COLIBRE L200m6 curve is from \citet{ChandroGomez2026}, with the model described by \citet{Schaye2026COLIBRE}; the FLARES values are from \citet{Lovell2023FLARES}. The other curves follow \citet{Weibel2025}: EAGLE \citep{Schaye2015,Crain2015}, GALFORM \citep{Lacey2016}, SHARK \citep{Lagos2018,Lagos2024}, SIMBA \citep{Dave2019}, and TNG100 \citep{Pillepich2018}. All plotted simulations adopt $M_\star>10^{10}\,M_\odot$ and $\mathrm{sSFR}<10^{-10}\,\mathrm{yr}^{-1}$. Dotted horizontal model segments mark the density corresponding to one galaxy in the simulated cosmological volume, $n=1/V_{\mathrm{sim}}$.}
  \label{fig:nds}
\end{figure}

\subsection{Number density of massive quiescent galaxies at $z\sim6$--8}
\label{sec:number_density}

The discovery of \qgcos\ and \qguds\ (see Section~\ref{sec:selection}) also significantly changes the count of MQGs at $z \gtrsim6$, and just the discovery alone suggests that the MINERVA medium-band photometry provides additional constraints on their redshifts and stellar populations, strengthening our selection reliability and sample completeness of MQGs at $z \gtrsim 6$. To test how the additional bands affect the inferred redshifts and stellar populations, we refit the observed photometry without the MINERVA MBs or any MIRI data (see Appendix~\ref{app:wbsonly} for more detail), and find that without the addition of the MBs and MIRI \qgcos\ and \qguds\ both have different sets of redshift solutions (extremely different in the case of \qguds) and also different inferred stellar populations. 

Since these two galaxies (along with \qgseven) represent the complete population of MQGs at $z \gtrsim6$ given our selection (see Section~\ref{sec:selection}), we calculate their number density across the three independent fields, using effective areas of $238.8$, $137.9$, and $80.4\,\mathrm{arcmin}^{2}$ for UDS, COSMOS, and EGS, respectively. As mentioned in Section~\ref{sec:selection}, these effective areas represent all regions in our mosaics with usable photometry and coverage in all 16 base NIRCam filters: the eight MINERVA medium bands and the eight ancillary filters (F090W, F115W, F150W, F200W, F277W, F356W, F410M and F444W). We also apply additional corrections to the effective areas to account for sub-areas that do not contribute usable sources to our catalog (e.g. areas around bright stars). The uncertainties combine the asymmetric Poisson errors of \citet{Gehrels1986} in quadrature with cosmic-variance estimates for the independent fields from the \texttt{cosmic-variance} package,\footnote{\url{https://pypi.org/project/cosmic-variance/}} developed by \citet{Jespersen2025} and based on \citet{Moster2011}. Our cosmic-variance calculations adopt the stellar mass bin $10.0<\log_{10}(M_\star/M_\odot)<10.5$, which encompasses the inferred stellar masses of our MQGs, and which is represented by use of $(b_0,b_1,b_2)=(0.053,3.07,1.225)$ as the galaxy bias parameters -- which are implemented by the \texttt{cosmic-variance} package and are also tabulated in Table~4 of \citet{Moster2011}. 

Figure~\ref{fig:nds} shows our measured number densities: over the full footprint, \qgcos\ and \qguds\ give  $n = 1.76^{+2.49}_{-1.46} \times 10^{-6}\,\mathrm{cMpc}^{-3}$ at $6 \leq z<7$, and adding \qgseven\ gives $n = 1.39^{+1.48}_{-0.97} \times 10^{-6}\,\mathrm{cMpc}^{-3}$ over $6 \leq z<8$, which we find is consistent with the measurement from \citet{Weibel2025}. In order to make sure that our measured number densities are not suffering from the effects of any mass-incompleteness, we scale the stellar masses of \qgseven, \qgcos, and \qguds\ all to the mass-selection limit of $\mathrm{log_{10}}(M_{*}/M_{\odot}) = 10$ and correspondingly their F444W magnitudes. We find that if \qgseven, \qgcos, and \qguds\ were observed to have stellar masses of $\mathrm{log_{10}}(M_{*}/M_{\odot}) = 10$, their F444W magnitudes would all remain over two magnitudes brighter than the measured 90\% flux-completeness limit for our UDS catalog of 27.4 AB (which is the brightest limiting magnitude of the three fields we consider). Therefore, we conclude that the galaxies in our sample are significantly brighter than the limiting magnitude of the UDS, COSMOS and EGS samples, and therefore we assume that our sample is mass-complete. 

Figure~\ref{fig:nds} also shows a compilation of observational measurements and the COLIBRE prediction adapted from \citet{ChandroGomez2026}, with additional model curves adapted from \citet{Weibel2025}. All plotted simulations use $M_\star>10^{10}\,M_\odot$ and $\mathrm{sSFR}<10^{-10}\,\mathrm{yr}^{-1}$. The observations use a mix of selections: \citet{Carnall2023Density,Baker2025,Stevenson2026,Ji2026} adopt the redshift-dependent cut $\mathrm{sSFR}<0.2/t_H$, where $t_H$ is the age of the Universe at a given redshift. We note that this redshift-dependent criterion is a less stringent selection at these redshifts, and e.g. corresponds to a $\log_{10}(\mathrm{sSFR}/\mathrm{yr}^{-1})\lesssim -9.6$ selection at $z=7$. In addition, \citet{Alberts2023} includes lower-mass galaxies and uses rest-frame colors, and \citet{Nanayakkara2025} imposes a higher mass limit. Similarly, the reported \citet{Carnall2023Density,Zhang2026} measurements are magnitude-selected, with the latter using e.g. $F444W<24$. We note that these choices in selection criteria can change which galaxies enter the count, especially recently quenched systems and those near the mass limit. 

The SFR timescale averaging can also play a subtle role as well. For \qgcos\ and \qguds, the median sSFRs fall below both quiescent cuts over 10 and 100\,Myr. As mentioned in Section~\ref{sec:results} -- the 100-Myr SFR average in \qgseven\ still includes substantial star formation before the decline, whereas its 10-Myr value, $\log_{10}(\mathrm{sSFR}_{10}/\mathrm{yr}^{-1})=-9.42^{+0.40}_{-0.79}$, is consistent with both quiescent cuts within $1\sigma$. Overall, our fitted mass, dust attenuation, and SFH for \qgseven\ agree well with the \pros\ results of \citet{Weibel2025}. However, we find slightly higher residual star formation activity which likely reflects (A) the rising SFHs favored by the \prosb\ prior \citep{Wang_2023} and (B) the effects of our photometry-limited fitting (although as is discussed in Section~\ref{sec:analysis} and shown in Table~\ref{tab:physical_properties}, we fix our model to the spectroscopic redshift when fitting \qgseven). Therefore we note that in this Letter we adopt the spectroscopic MQG classification from \citet{Weibel2025} for \qgseven, not a cut on our inferred 100-Myr or 10-Myr averages -- although as mentioned above the latter is consistent with the $\mathrm{sSFR}<10^{-10}\,\mathrm{yr}^{-1}$ QG selection within the 68\% confidence interval for the 10-Myr time-interval. The effect of the averaging window is also seen in COLIBRE, where the 100-Myr selection gives fewer high-redshift MQGs than the 10-Myr selection \citep{ChandroGomez2026}.

We stress that the availability of the medium bands matters before any of these selections are applied. In fact, we find that neither \qgcos\ nor \qguds\ appears in the highest-redshift bins of e.g. \citet{Baker2025} or \citet{Ji2026}, whose selection lacked the MINERVA medium-band coverage for these targets. The added bands locate the Balmer break and separate it from emission-line excesses, reducing both incorrect photometric redshift estimates and sample contamination from non-QGs/BBGs \citep{Suess2024,Muzzin2025}. We assert that recovering two missed galaxies is a substantial change for a population previously represented in these fields by only one object at these redshifts. The MBs therefore give a more complete photometric census without the targeting and redshift-success requirements of spectroscopy.

As shown in Figure~\ref{fig:nds}, with the enlarged sample, the abundance averaged over $6 \leq z<8$ remains around 100 times the unperturbed FLARES prediction at $z=7$ \citep{Lovell2023FLARES,Weibel2025}. However, our combined observational measurement now demonstrates a reduction in fractional uncertainty as compared to the published measurement from \citet{Weibel2025}, despite including cosmic variance. The larger sample size of MQGs at $z \gtrsim6$ ($N=3$ as compared to $N=1$) reduces the fractional counting uncertainty, while the use of three fields (COSMOS, UDS and EGS), which are widely separated on the sky, helps mitigate the effects of cosmic variance.

We note that the newer COLIBRE simulation predicts more MQGs than FLARES at $z\simeq6$, and comes closer to the observations \citep{ChandroGomez2026}. However, comparing at the midpoints of our redshift bins, our central number densities over $6 \leq z<7$ and $6 \leq z<8$ are still $\sim$14 and $\sim$22 times the unperturbed COLIBRE prediction at $z=6.5$ and its extrapolated value at $z=7$, respectively. The latter is estimated by linearly extrapolating the final two nonzero points in $\log_{10}n$ as a function of redshift. The dotted horizontal lines in Figure~\ref{fig:nds} indicate the number densities corresponding to one galaxy in the respective simulation volumes ($n=1/V_{\mathrm{sim}}$). Our central number densities lie $\sim$14 and $\sim$11 times above this reference level for COLIBRE, respectively, with even the lower bounds of our observational uncertainty ranges exceeding this level by factors of $\sim$2 and $\sim$3, respectively. These finite-volume ``upper-limit'' estimates are useful reference limits since they encode the limited cosmological volumes represented in the simulations as compared to our measurements -- although they do not necessarily correspond to a specified statistical confidence level. Larger simulation volumes at comparable resolution would allow the abundance of MQGs at these redshifts to be better constrained.

We also note that, as discussed by \citet{ChandroGomez2026} and \citet{Chaikin2026}, adding mock observational noise to the simulated SFRs and/or stellar masses in COLIBRE before selection can raise the inferred number densities, which helps to ease the discrepancy. However, even when the COLIBRE number densities are boosted by (A) the addition of mock observational noise, and (B) the use of the $\mathrm{sSFR}<0.2/t_H$ selection criterion for MQGs, which is less stringent at $z \gtrsim 6$ than requiring $\mathrm{sSFR}<10^{-10}\,\mathrm{yr}^{-1}$, the predicted number densities at $z=6.5$ and $z=7$ remain below our central measurements by factors of $\sim$2 and $\sim$5, respectively, although these differences are comparable to the observational uncertainties.

\section{Conclusions}\label{sec:conc}

In this Letter we presented two newly-discovered massive ($\log_{10}(M_*/M_{\odot})\sim10.1$--$10.2$) quiescent galaxies, \qgcos\ and \qguds, at $z\sim6$, revealed by recent MINERVA medium-band NIRCam and MIRI observations. The main results are:

\begin{itemize}

\item The medium bands resolve strong Balmer breaks in \qgcos\ and \qguds\ and strongly disfavor emission-line-dominated interpretations of the break, resulting in robust photometric redshift measurements. The full SED fits show that their high stellar masses are accompanied by minimal recent star formation.

\item NIRCam medium-band photometry is crucial to identify these high-z quiescent galaxies and to measure their number densities. Both \qgcos\ and \qguds\ were missed as $z\sim6$ MQGs by previous broad-band only searches, suggesting that searches lacking medium bands can miss a very significant fraction (2 of 3, in this case) of MQGs at $z\gtrsim6$.

\item The formation redshifts of their inferred SFHs are around $z\sim8$--10. Their reconstructed histories make them plausible descendants of \qgseven\ and $z\sim10$--14 spectroscopically confirmed UV-bright galaxies, with \qgcos\ showing the closest match and \qguds\ allowing for more extended paths into quiescence.

\item Including \qgseven, we find $n = 1.39^{+1.48}_{-0.97} \times 10^{-6}\,\mathrm{cMpc}^{-3}$ over $6 \leq z<8$, much greater than the unperturbed FLARES and extrapolated (unperturbed) COLIBRE predictions near $z\sim7$ when an MQG selection of $\mathrm{sSFR} < 10^{-10} \ \mathrm{yr}^{-1}$ is adopted. The 3x larger sample reduces the fractional Poisson error, while surveying three independent fields helps mitigate cosmic variance. Our measurement therefore confirms the theoretical challenges in producing enough galaxies that both grow and quench rapidly before the end of the Epoch of Reionization.
\end{itemize}

Deep JWST/NIRSpec stellar continuum spectroscopy of \qgcos\ and \qguds\ would 1) provide their spectroscopic redshift measurements, and, most importantly, 2) sharpen the constraints on the stellar ages and the timescales of recent and past star formation activities via precise measurements of the galaxies’ Balmer break strengths and Balmer absorption features \citep{Suess2022}. Other rest-frame optical stellar absorption features would provide measurements of the stellar metallicity and alpha-element abundances, independently probing the formation and quenching timescales.

Even without nominal spectroscopic data, the MINERVA NIRCam medium-band sampling of the SEDs effectively acts as a low-resolution spectroscopic data set, enabling, for the first time, 1) the discovery of these previously missed galaxies, and 2) robust enough characterization of their stellar population properties and their star-formation histories to make evolutionary connections with some of the most extreme spectroscopically confirmed galaxies in the first billion years of the Universe.

\vspace{-0.5cm}

\begin{acknowledgments}
This work is based in part on observations made with the NASA/ESA/CSA James Webb Space Telescope obtained from the Space Telescope Science Institute, which is operated by the Association of Universities for Research in Astronomy, Inc., under NASA contract NAS 5-03127. Financial support for program JWST-GO-7814 is gratefully acknowledged and is provided by NASA through grants from the Space Telescope Science Institute, which is operated by the Association of Universities for Research in Astronomy, Incorporated, under NASA contract NAS 5-03127. 

The authors acknowledge the Tufts University High Performance Computing Cluster,\footnote{\url{https://it.tufts.edu/high-performance-computing}} which was utilized for the research reported in this paper. This research used the Canadian Advanced Network For Astronomy Research (CANFAR) operated in partnership by the Canadian Astronomy Data Centre and The Digital Research Alliance of Canada with support from the National Research Council of Canada, the Canadian Space Agency, CANARIE, and the Canada Foundation for Innovation. The Cosmic Dawn Center is funded by the Danish National Research Foundation under grant DNRF140.

D.M. acknowledges generous support from the Leonard and Jane Holmes Bernstein Professorship in Evolutionary Science. A.M. acknowledges the support of the Canadian Space Agency (CSA) via grant 25JWGO4A08, as well as support from the Yavin Family Fund. I.M. acknowledges the support from Grant 63667 from the John Templeton Foundation. Any opinions, findings, and conclusions or recommendations expressed in this material are those of the authors and do not necessarily reflect the views of the John Templeton Foundation. J.A.D. acknowledges support from the Dunlap Institute, funded through an endowment established by the David Dunlap family and the University of Toronto.

We acknowledge the use of OpenAI/ChatGPT as a generative AI tool to help refine and edit the text and to develop computer code used in this Letter. All figures, quoted values and statements in this Letter are verified by the authors. 

\end{acknowledgments}

\facilities{HST(ACS, WFC3), JWST(NIRCam, MIRI, NIRSpec)}

\software{\pros\ \citep{prospector2021},
          \textsc{FSPS} \citep{fsps2009,fsps2010b},
          \textsc{dynesty} \citep{Speagle2020},
          \textsc{Astropy} \citep{2013A&A...558A..33A,2018AJ....156..123A,2022ApJ...935..167A},
          \textsc{Cloudy} \citep{Ferland2013},
          \textsc{Source Extractor} \citep{1996A&AS..117..393B},
          \textsc{cosmic-variance} \citep{Jespersen2025,Moster2011},
          \textsc{SciPy} \citep{scipy2020},
          \textsc{Photutils} \citep{photutils2025},
          \textsc{matplotlib} \citep{matplotlib2007},
          \textsc{numpy} \citep{numpy2011},
          \grizli{} \citep[\url{https://github.com/gbrammer/grizli}]{grizli},
          \textsc{astrodrizzle} \citep{Gonzaga2012},
          \textsc{pypher} \citep{Boucaud2016},
          \textsc{sedpy} \citep{Johnson2021sedpy},
          \textsc{emcee} \citep{ForemanMackey2013},
          \textsc{pandas} \citep{mckinney-proc-scipy-2010, reback2020pandas},
          \textsc{aperpy} \citep{Weaver2024},
          \textsc{numpyro} \citep{Phan2019},
          \densebasis\ \citep{iyer_2019},
          \textsc{stpsf} \citep{Perrin2011, Perrin2012, Perrin2014}
          }

\appendix

\section{\texorpdfstring{\prosb}{Prospector-beta} modeling details}
\label{sec:priors}

\begin{table*}[ht!]
    \centering
    \caption{Free parameters and priors of the Prospector-$\beta$ model.}
    \label{tab:prospector_beta_priors}
    \small
    \renewcommand{\arraystretch}{1.}
    \begin{tabular*}{\textwidth}{@{\extracolsep{\fill}} l c l @{}}
        \hline\hline
        Parameter & Prior & Range \\
        \hline
        Redshift, $z$ & Joint $\beta$ & $[10^{-3},\,20]$ \\
        Formed stellar mass, $\log_{10}(M_{\mathrm{formed}}/M_\odot)$
        & Joint $\beta$ & $[6.0,\,12.5]$ \\
        Stellar metallicity, $\log_{10}(Z_\star/Z_\odot)$
        & Joint $\beta$ & $[-1.98,\,0.19]$ \\
        $\log_{10}(\mathrm{SFR}_i/\mathrm{SFR}_{i+1})$, $i=0,\ldots,9$
        & Joint $\beta$ (scale $0.3$) & $[-5.0,\,5.0]$ \\
        \hline
        Diffuse-dust optical depth, $\tau_{V,2}$
        & Uniform & $[0.0,\,4.0]$ \\
        Birth-cloud attenuation ratio, $\tau_{V,1}/\tau_{V,2}$
        & Uniform & $[0.0,\,2.0]$ \\
        Dust attenuation slope, $n$
        & Uniform & $[-1.0,\,0.4]$ \\
        Gas metallicity, $\log_{10}(Z_{\mathrm{gas}}/Z_\odot)$
        & Uniform & $[-2.0,\,0.5]$ \\
        Ionization parameter, $\log_{10}U$
        & Uniform & $[-4.0,\,-1.0]$ \\
        AGN normalization, $\log_{10}f_{\mathrm{AGN}}$
        & Uniform & $[-5.0,\,\log_{10}3]$ \\
        AGN optical depth, $\log_{10}\tau_{\mathrm{AGN}}$
        & Uniform & $[\log_{10}5,\,\log_{10}150]$ \\
        \hline\hline
    \end{tabular*}
\end{table*}

Table~\ref{tab:prospector_beta_priors} lists the free parameters and priors. The mass prior applies to the total mass formed in stars; Table~\ref{tab:physical_properties} reports the surviving stellar mass. Ten adjacent-bin SFR ratios describe the eleven-bin history, with redshift, mass, metallicity, and SFH linked by the joint $\beta$ prior \citep{Wang_2023}. For \qgcos\ and \qguds, we fit the redshift over the full range listed in Table~\ref{tab:prospector_beta_priors}. For \qgseven, we adopt a narrow uniform prior centered on the spectroscopic redshift ($z_{\mathrm{spec}} = 7.2718$) with a half-width of $0.0015$ (see Section~\ref{sec:analysis}).

\section{\texorpdfstring{\densebasis}{Dense Basis} modeling details}\label{app:db}

Table~\ref{tab:db_priors} lists the free parameters and priors for our \densebasis fitting that was used to select \qgcos\ and \qguds\ (see Section~\ref{sec:selection}). The SFH quantile times are expressed as fractions of the age of the Universe at the observed redshift. For an unbiased prior on galaxy ages, the \(t_{50}\) parameter is drawn from a uniform prior, while \(t_{25}\) and \(t_{75}\) are sampled conditionally from uniform priors to enforce their temporal ordering. Small buffers are applied to edges of the priors to prevent possible edge effects in the SFH construction phase.

For our \densebasis\ fitting -- we make several modifications to the publicly available version\footnote{\url{https://dense-basis.readthedocs.io/en/latest/}}. These modifications include: (1) allowing negative photometric fluxes with positive/well-defined uncertainties to contribute to the fit, (2) using \textsc{sedpy} \citep{Johnson2021sedpy} to perform the model photometry in the fitted filters on each FSPS-generated template, (3) re-defining the likelihood function to be based on the sum of the squared-residuals for each fitted band (as opposed to the mean), and (4) scaling each template stored in the \densebasis\ atlas to the observed data individually using a single re-normalization scaling factor defined as the amplitude that minimizes the sum of the squares of the residuals for each individual template in the atlas. The scaling factor for each template for each fit is defined below in Equation~\ref{eq:normalization}, where $f_i$ and $\sigma_i$ are the observed flux and its uncertainty (including the adopted error floor) in photometric band $i$, respectively, and $m_{ij}$ is the un-normalized model flux of template $j$ in that band. 

\begin{equation}
a_j =  \left( \displaystyle\sum_{i=1}^{N_{\rm bands}} f_i m_{ij}/\sigma_i^2 \right) \ \Big/ \ \left(\displaystyle\sum_{i=1}^{N_{\rm bands}} m_{ij}^2/\sigma_i^2\right)
\label{eq:normalization}
\end{equation}

We note that a very small fraction of fits to the full MINERVA catalogs ``fail'' (i.e. have posteriors that are represented by only a very small number of good-fitting templates) with the re-definition of the likelihood to use the sum of the squared-residuals for each fitted band, due to the finite size of the pre-gridded atlas. We consider these ``failed'' sources to be ill-represented by our \densebasis\ model, and so to account for this we re-fit only this small subset with a higher $10\%$ error floor on the observed photometry (as opposed to the fiducial error floor of $5\%$). 

For each galaxy, the redshift prior is restricted to a uniform window ``prior'' constructed from \eazy\ \citep{brammer2008} fitting. Specifically, the windows are centered on $z_{\mathrm{best}}=(z_{84}+z_{16})/2$, with half-width $\Delta z=\max[(z_{84}-z_{16})/2,\, |z_{\mathrm{ml}}-z_{\mathrm{best}}|+0.1]$. Here, $z_{16}$ and $z_{84}$ are the 16th and 84th percentile redshifts inferred by \eazy, while $z_{\mathrm{ml}}$ is the maximum-likelihood redshift. This prescription ensures that the fitting window encompasses the \eazy\ redshift uncertainty and includes $z_{\mathrm{ml}}$ with an additional padding of 0.1. In the event of a failed \eazy\ fit, we fit the redshift using the full \densebasis\ atlas. Our \eazy\ fitting uses the same custom set of templates from \citet{CANUCSDR1} which is based on ``set 3'' from \citet{Larson2023}. We choose to apply zeropoint iteration corrections within \eazy\, and turn off the optional magnitude and $\beta$-slope priors for unbiased measurements. Our \densebasis\ and \eazy\ fits are both run on the ``super'' HST and NIRCam photometry (see Section~\ref{sec:data}), not including MIRI fluxes. Our \eazy\ fits apply a systematic error of 5\% in the configuration file, and our \densebasis\ fits adopt a 5\% error floor on the observed photometry before fitting. We note that our \densebasis\ fitting adopts a flat $\Lambda$CDM cosmology with $H_0=70 \ \mathrm{km/s/Mpc}$, $\Omega_m=0.3$ and $\Omega_{\Lambda}=0.7$ to map redshift to lookback time.

\begin{table*}[ht!]
    \centering
    \caption{Parameters and priors of the \texttt{Dense Basis} model.}
    \label{tab:db_priors}
    \small
    \renewcommand{\arraystretch}{1.}
    \begin{tabular*}{\textwidth}{@{\extracolsep{\fill}} l c l @{}}
        \hline\hline
        Parameter & Prior & Range / Value \\
        \hline
        Stellar mass, $\log_{10}(M_\star/M_\odot)$
        & Uniform & $[7.0,\,12.0]$ \\
        Specific star formation rate, $\log_{10}(\mathrm{sSFR}/\mathrm{yr}^{-1})$
        & Uniform & $[-14.0,\,-6.0]$ \\
        SFH quantile, $t_{50}$
        & Uniform & $[0.025,\,0.975]$ \\
        SFH quantile, $t_{25}$
        & Conditional uniform & $[0.01,\,t_{50}]$ \\
        SFH quantile, $t_{75}$
        & Conditional uniform & $[t_{50},\,0.99]$ \\
        Stellar metallicity, $\log_{10}(Z/Z_\odot)$
        & Uniform & $[-1.5,\,0.25]$ \\
        Diffuse $V$-band optical depth, $\tau_V$
        & Uniform & $[0.0,\,4.0]$ \\
        Redshift (atlas), $z$
        & Uniform & $[0.005,\,12.0]$ \\
        Redshift (fitting), $z$
        & \eazy-informed uniform & $[z_{\mathrm{best}}-\Delta z,\,z_{\mathrm{best}}+\Delta z]$ \\
        \hline
        Number of $t_x$ parameters
        & Fixed & $3$ \\
        Dynamic SFH decoupling
        & Fixed & No \\
        SFH decoupling time
        & Fixed & 0 \\
        Atlas size
        & Fixed & $N= 10^8$ \\
        Dust attenuation law
        & Fixed & Calzetti \citep{calzetti} \\
        \hline\hline
    \end{tabular*}
\end{table*}

\section{Morphology of the two new quiescent galaxies}\label{app:morph}

We measure the morphology of these sources by fitting S\'ersic profiles with \texttt{pysersic}~\citep{Pasha2023}. The full MINERVA morphology catalog will be described in an upcoming paper (Cutler et al. in prep) but the pipeline is a minimally modified version of that described in \citet{Zhang2026Morphology} used for the UNCOVER/MegaScience survey utilizing the new Fourier Emulator rendering method described in~\citet{Miller2026}. In short, single S\'ersic profiles are fitted to each galaxy with flat priors on $n$, the S\'ersic index, and $r_{\rm eff}$, the effective radius. We utilize the NUTS sampler implemented in \texttt{numpyro} for Bayesian inference~\citep{HoffmanGelman2014,Phan2019}. See~\citet{Zhang2026Morphology} for a detailed description of the pipeline and the verification using injection-recovery tests. We use \textsc{stpsf} \citep{Perrin2011, Perrin2012, Perrin2014} to build model effective point-spread functions (ePSFs) for each NIRCam detector at the date of each observation. For every exposure, we evaluate the ePSF at the source’s position on the detector, then drizzle those ePSFs onto the mosaic grid using the same kernel, ``pixfrac'', and exposure weights as the mosaic itself. This method accounts for the effects of spatially-varying ePSFs, which is important for mosaics such as ours for which a single observed filter can include superimposed observations with multiple varying position angles, depths and observational epochs.   

Both of the newly discovered galaxies presented in this paper are small, but resolved, with high index profiles similar to previously discovered high redshift quiescent galaxies. To estimate the effective radius of these sources we average the measured effective radius in F277W, F356W and F444W. For \qguds\ and \qgcos\ we measure angular radii of $0.0456 \pm 0.0077$ and $0.0759 \pm 0.011$ arcsec, respectively, which correspond to $264\pm44$ and $432\pm64$ pc, respectively. Both galaxies have high measured S\'ersic indices of $3.90_{-1.14}^{+1.23}$ and $5.55_{-0.55}^{+0.31}$ in F356W for \qguds\ and \qgcos, respectively. As mentioned in Section~\ref{sec:selection} -- LRDs can often be selected along with and/or confused with high redshift QGs. However LRDs are observed, and often defined, to be point-source like at rest frame optical wavelengths. Since (A) both galaxies are resolved and (B) neither meets our V-shaped continuum selection based on \citet{Kocevski2025} (see Section~\ref{sec:selection}), we are confident that they are not LRDs and can be modeled and interpreted as quiescent galaxies. The measured effective radius for each galaxy in each of the 3 bands analyzed is at least $2\sigma$ away from the lower limit of the prior (which is 0.02 arcsec, or 0.5 pixels), except for \qguds\ in F444W, which is 1.7$\sigma$ discrepant. Following the procedure in \citet{Hviding2025}, we analyze the 95th percentile of the $r_{\rm eff}$ distribution and find it lies above the published point-source limit for each source in all three bands. 

\section{\prosb\ Fitting Without MIRI/MINERVA Medium Bands}\label{app:wbsonly}

\begin{figure}[!ht]
  \centering
  \includegraphics[width=0.85\columnwidth]{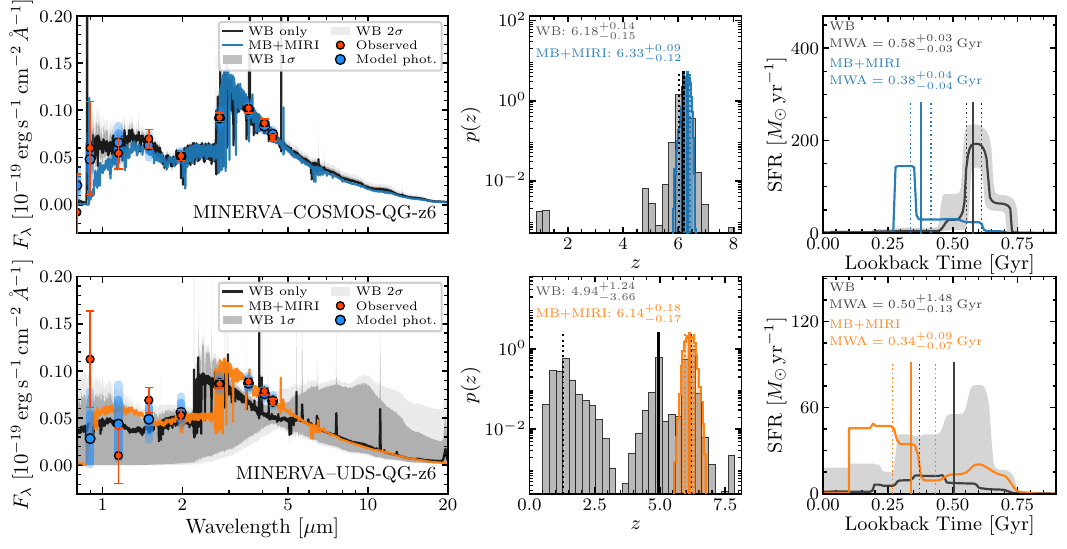}
  \caption{\prosb\ posterior quantities from fits without the MINERVA MBs or any MIRI data for \qgcos\ (top) and \qguds\ (bottom). The left panels show the posterior SEDs as presented in Figure~\ref{fig:seds} plotted using 1000 models randomly sampled from the posteriors of each fit. The middle panels show the redshift-probability distributions using the complete set of \textsc{dynesty}-derived samples to ensure all possible redshift solutions are accounted for. The right panels show the posterior SFHs for the fits without the MINERVA MBs or any MIRI data with the median at each lookback time shown as the solid black line and the grey shaded region representing the $1\sigma$ region. In the left and right panels, the median SED and SFH from the fiducial full-photometry fits (as shown in Figure~\ref{fig:seds}) are shown in the blue and orange for \qgcos\ and \qguds, respectively, for reference. In the middle panels, the redshift-probability distributions for the full-photometry fits are shown in the same colors.}
  \label{fig:wbfits}
\end{figure}

\begin{figure}[!ht]
  \centering
  \includegraphics[width=0.85\columnwidth]{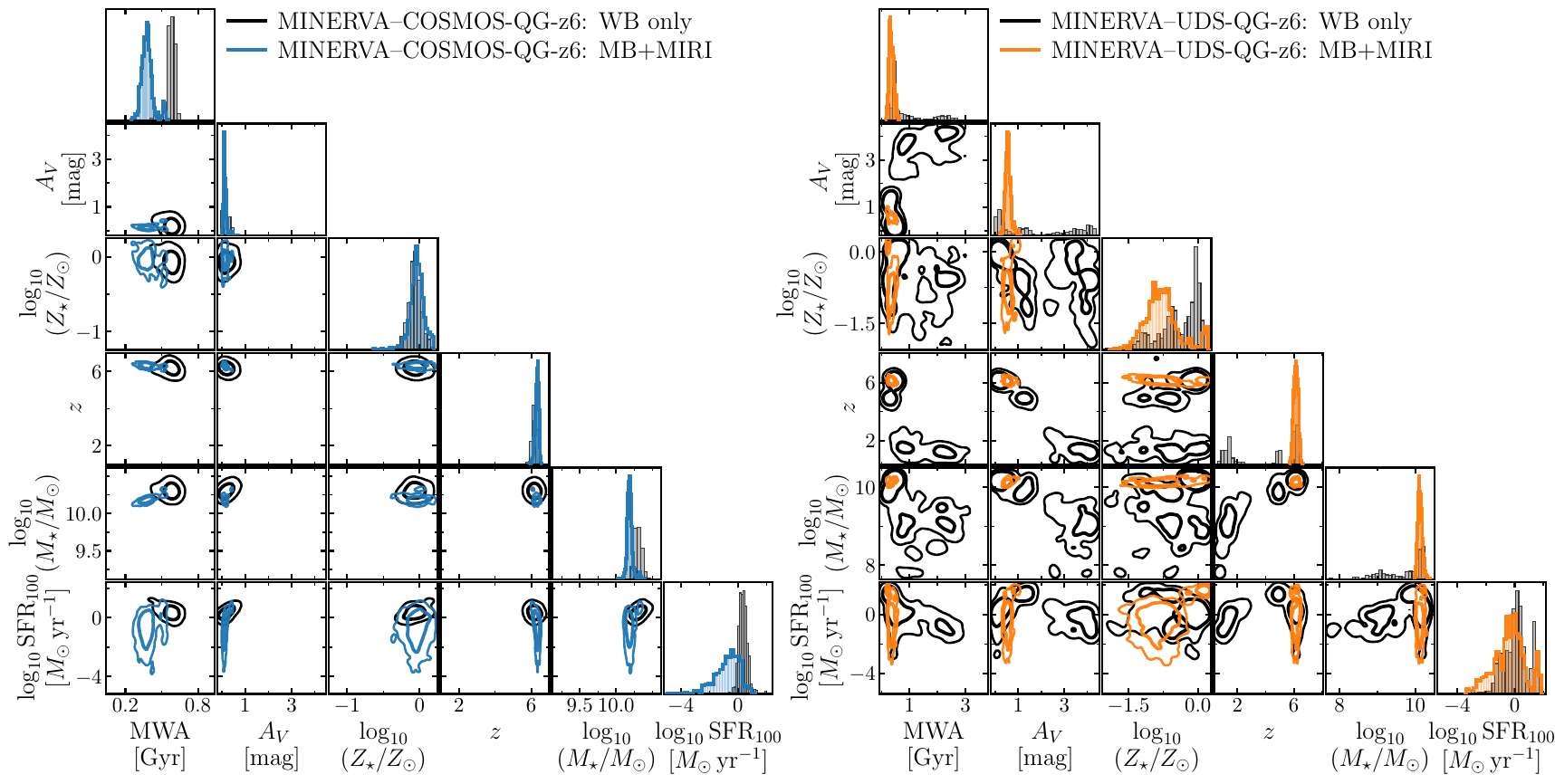}
  \caption{\prosb\ posterior corner plots plotted using 1000 models randomly sampled from the posterior of each fit, for \qgcos\ (left) and for \qguds\ (right). Grey contours show the 1 and 2$\sigma$ levels for each of the fits without the MIRI or MINERVA MB data, and the colored contours show the 1 and 2$\sigma$ levels for the full-photometry fits in blue and orange for \qgcos\ and \qguds, respectively. We note that in this figure, $A_V$ is estimated as 1.086$\times$dust2, where dust2 represents the optical depth applied to old ($t>10$~Myr) stellar light.}
  \label{fig:corners}
\end{figure}

Figure~\ref{fig:wbfits} shows the effects of re-fitting \qgcos\ and \qguds\ without the MINERVA medium bands or the MIRI photometry (which is already only available for \qgcos). The modeling without the MBs or MIRI uses the same \prosb\ model described in Sections~\ref{sec:prosb} and \ref{sec:priors}. In the case of \qguds\ we find that without the MINERVA MBs, an accurate redshift cannot be secured, as demonstrated by the very broad inferred redshift probability distribution, which is characterized by a redshift value of $z=4.94^{+1.24}_{-3.66}$. The uncertainty in redshift propagates into the inferred values of the other stellar population parameters, as is shown by the grey contours in Figure~\ref{fig:corners}. 

Interestingly, the \prosb\ fit for \qgcos\ without the MINERVA or MIRI data finds a redshift which is similar (consistent within $\sim1\sigma$) to that from the full-photometry fit. However, as is shown in the middle panel of Figure~\ref{fig:wbfits}, low-redshift solutions ($z\sim1$) for \qgcos\ cannot be fully excluded until the MINERVA and MIRI data are included. In addition, as is shown in the corner plot for \qgcos, and also by the different shapes between the SFHs with and without the additional filters -- the MINERVA MBs and MIRI data seem to drive the \prosb\ fitting towards a different SFH/inferred set of stellar population parameters. The fit without the MINERVA MBs or the MIRI is older, more massive, and has a higher star-formation rate averaged over the last 100Myr.

We hypothesize that \qgcos\ may have been missed as a $z\sim6$ MQG by previous broad-band only searches that may have used PRIMER-only NIRCam short-wavelength broad band mosaics. The depth in three of the NIRCam short-wavelength broad band filters (F115W, F150W and F200W) in our mosaics in the COSMOS field is bolstered significantly in effective exposure time by overlapping observations from both COSMOS-Web \citep{Casey_2023} and COSMOS-3D \citep{c3d_prop} (many of which are relatively recent) as compared to the PRIMER observations alone. The fit to \qguds\ illustrates how shallower short-wavelength broad band photometry could affect a fit without the MINERVA MBs or MIRI. The F115W, F150W and F200W photometry for \qguds\ is noisier than that for \qgcos\ (see red points in lower left panel of Figure~\ref{fig:wbfits}), which is likely a major contributing factor to the exceptionally broad redshift posterior in \qguds\ as compared to \qgcos. 

Overall, as is mentioned in Sections~\ref{sec:number_density} and \ref{sec:conc}  we conclude from this exercise that the MINERVA MBs (along with the MIRI data in the case of \qgcos) are extremely important to accurately characterize the physical properties of \qgcos\ and \qguds. The additional photometry helps us both to secure the photometric redshifts by ruling out competing redshift solutions, and to infer the galaxies' physical properties more robustly.

\vspace{+4cm}

\bibliographystyle{aasjournalv7}
\bibliography{references}

@article{Phan2019,
  author = {{Phan}, Du and {Pradhan}, Neeraj and {Jankowiak}, Martin},
  title = {{Composable Effects for Flexible and Accelerated Probabilistic Programming in NumPyro}},
  journal = {arXiv e-prints},
  year = {2019},
  month = {dec},
  pages = {arXiv:1912.11554},
  doi = {10.48550/arXiv.1912.11554},
  archivePrefix = {arXiv},
  eprint = {1912.11554},
  primaryClass = {stat.ML},
  note = {Presented at the NeurIPS 2019 Workshop on Program Transformations for Machine Learning}
}

@article{HoffmanGelman2014,
  author = {{Hoffman}, Matthew D. and {Gelman}, Andrew},
  title = {{The No-U-Turn Sampler: Adaptively Setting Path Lengths in Hamiltonian Monte Carlo}},
  journal = {Journal of Machine Learning Research},
  year = {2014},
  volume = {15},
  number = {47},
  pages = {1593--1623},
  archivePrefix = {arXiv},
  eprint = {1111.4246},
  url = {https://jmlr.org/papers/v15/hoffman14a.html}
}

@article{Miller2026,
  author = {{Miller}, Tim B. and {Pasha}, Imad},
  title = {{Using Symbolic Regression to Emulate the Radial Fourier Transform of the S{\'e}rsic Profile for Fast, Accurate and Differentiable Galaxy Profile Fitting}},
  journal = {The Open Journal of Astrophysics},
  year = {2026},
  month = {apr},
  volume = {9},
  doi = {10.33232/001c.160755}
}

@article{Hviding2025,
  author = {{Hviding}, Raphael E. and {de Graaff}, Anna and {Miller}, Tim B. and {Setton}, David J. and {Greene}, Jenny E. and {Labb{\'e}}, Ivo and {Brammer}, Gabriel and {Bezanson}, Rachel and {Boogaard}, Leindert A. and {Cleri}, Nikko J. and others},
  title = {{RUBIES: A spectroscopic census of little red dots: All point sources with v-shaped continua have broad lines}},
  journal = {\aap},
  year = {2025},
  month = {oct},
  volume = {702},
  pages = {A57},
  doi = {10.1051/0004-6361/202555816},
  archivePrefix = {arXiv},
  eprint = {2506.05459},
  primaryClass = {astro-ph.GA}
}

@article{Bunker2023,
  author = {Bunker, Andrew J. and Saxena, Aayush and Cameron, Alex J. and others},
  title = {{JADES NIRSpec spectroscopy of GN-z11: Lyman-$\alpha$ emission and possible enhanced nitrogen abundance in a $z=10.60$ luminous galaxy}},
  journal = {\aap},
  year = {2023},
  volume = {677},
  pages = {A88},
  doi = {10.1051/0004-6361/202346159},
  archivePrefix = {arXiv},
  eprint = {2302.07256},
  primaryClass = {astro-ph.GA}
}

@article{Castellano2024,
  author = {Castellano, Marco and Napolitano, Lorenzo and Fontana, Adriano and others},
  title = {{JWST NIRSpec Spectroscopy of the Remarkable Bright Galaxy GHZ2/GLASS-z12 at Redshift 12.34}},
  journal = {\apj},
  year = {2024},
  volume = {972},
  pages = {143},
  doi = {10.3847/1538-4357/ad5f88},
  archivePrefix = {arXiv},
  eprint = {2403.10238},
  primaryClass = {astro-ph.GA}
}

@article{Carniani2024,
  author = {Carniani, Stefano and Hainline, Kevin N. and D'Eugenio, Francesco and others},
  title = {{Spectroscopic confirmation of two luminous galaxies at a redshift of 14}},
  journal = {Nature},
  year = {2024},
  volume = {633},
  pages = {318--322},
  doi = {10.1038/s41586-024-07860-9},
  archivePrefix = {arXiv},
  eprint = {2405.18485},
  primaryClass = {astro-ph.GA}
}

@article{Naidu2026,
  author = {Naidu, Rohan P. and Oesch, Pascal A. and Brammer, Gabriel and others},
  title = {{A Cosmic Miracle: A Remarkably Luminous Galaxy at $z_{\mathrm{spec}}=14.44$ Confirmed with JWST}},
  journal = {The Open Journal of Astrophysics},
  year = {2026},
  volume = {9},
  doi = {10.33232/001c.156033},
  archivePrefix = {arXiv},
  eprint = {2505.11263},
  primaryClass = {astro-ph.GA}
}

@article{SomervilleDave2015,
  author = {Somerville, Rachel S. and Dav{\'e}, Romeel},
  title = {{Physical Models of Galaxy Formation in a Cosmological Framework}},
  journal = {\araa},
  year = {2015},
  volume = {53},
  pages = {51--113},
  doi = {10.1146/annurev-astro-082812-140951},
  archivePrefix = {arXiv},
  eprint = {1412.2712},
  primaryClass = {astro-ph.GA}
}

@article{Carnall2023,
  author = {Carnall, Adam C. and McLure, Ross J. and Dunlop, James S. and others},
  title = {{A massive quiescent galaxy at redshift 4.658}},
  journal = {Nature},
  year = {2023},
  volume = {619},
  pages = {716--719},
  doi = {10.1038/s41586-023-06158-6},
  archivePrefix = {arXiv},
  eprint = {2301.11413},
  primaryClass = {astro-ph.GA}
}

@article{deGraaff2025,
  author = {de Graaff, Anna and Setton, David J. and Brammer, Gabriel and others},
  title = {{Efficient formation of a massive quiescent galaxy at redshift 4.9}},
  journal = {Nature Astronomy},
  year = {2025},
  volume = {9},
  pages = {280--292},
  doi = {10.1038/s41550-024-02424-3}
}

@article{Weibel2025,
  author = {Weibel, Andrea and de Graaff, Anna and Setton, David J. and others},
  title = {{RUBIES Reveals a Massive Quiescent Galaxy at $z=7.3$}},
  journal = {\apj},
  year = {2025},
  volume = {983},
  pages = {11},
  doi = {10.3847/1538-4357/adab7a},
  archivePrefix = {arXiv},
  eprint = {2409.03829},
  primaryClass = {astro-ph.GA}
}

@article{Lovell2023FLARES,
  author = {Lovell, Christopher C. and Roper, Will and Vijayan, Aswin P. and others},
  title = {{First light and reionisation epoch simulations (FLARES) -- VIII. The emergence of passive galaxies at $z\geq5$}},
  journal = {\mnras},
  year = {2023},
  volume = {525},
  pages = {5520--5539},
  doi = {10.1093/mnras/stad2550},
  archivePrefix = {arXiv},
  eprint = {2211.07540},
  primaryClass = {astro-ph.GA}
}

@article{Lagos2025,
  author = {Lagos, Claudia del P. and Valentino, Francesco and Wright, Ruby J. and others},
  title = {{The diverse star formation histories of early massive, quenched galaxies in modern galaxy formation simulations}},
  journal = {\mnras},
  year = {2025},
  volume = {536},
  pages = {2324--2354},
  doi = {10.1093/mnras/stae2626},
  archivePrefix = {arXiv},
  eprint = {2409.16916},
  primaryClass = {astro-ph.GA}
}

@article{Turner2026,
  author = {Turner, Jack C. and Roper, Will J. and Vijayan, Aswin P. and Newman, Sophie L. and Wilkins, Stephen M. and Lovell, Christopher C. and Liao, Shihong and Seeyave, Louise T. C.},
  title = {{The nature of high-redshift massive quiescent galaxies -- searching for RUBIES-UDS-QG-z7 in FLARES}},
  journal = {\mnras},
  year = {2026},
  volume = {546},
  pages = {stag214},
  doi = {10.1093/mnras/stag214},
  archivePrefix = {arXiv},
  eprint = {2509.16111},
  primaryClass = {astro-ph.GA}
}

@article{RB24,
  author = {Roberts-Borsani, Guido and Treu, Tommaso and Shapley, Alice and others},
  title = {{Between the Extremes: A JWST Spectroscopic Benchmark for High-redshift Galaxies Using $\sim500$ Confirmed Sources at $z\geq5$}},
  journal = {\apj},
  year = {2024},
  volume = {976},
  pages = {193},
  doi = {10.3847/1538-4357/ad85d3},
  archivePrefix = {arXiv},
  eprint = {2403.07103},
  primaryClass = {astro-ph.GA}
}

@article{Wang2024,
  author = {Wang, Bingjie and Leja, Joel and de Graaff, Anna and others},
  title = {{RUBIES: Evolved Stellar Populations with Extended Formation Histories at $z\sim7$--8 in Candidate Massive Galaxies Identified with JWST/NIRSpec}},
  journal = {\apjl},
  year = {2024},
  volume = {969},
  pages = {L13},
  doi = {10.3847/2041-8213/ad55f7},
  archivePrefix = {arXiv},
  eprint = {2405.01473},
  primaryClass = {astro-ph.GA}
}

@article{Suess2024,
  author = {Suess, Katherine A. and Weaver, John R. and Price, Sedona H. and others},
  title = {{Medium Bands, Mega Science: A JWST/NIRCam Medium-band Imaging Survey of A2744}},
  journal = {\apj},
  year = {2024},
  volume = {976},
  pages = {101},
  doi = {10.3847/1538-4357/ad75fe},
  archivePrefix = {arXiv},
  eprint = {2404.13132},
  primaryClass = {astro-ph.GA}
}

@article{Muzzin2025,
  author = {Muzzin, Adam and Suess, Katherine A. and Marchesini, Danilo and others},
  title = {{MINERVA: A NIRCam Medium-band and MIRI Imaging Survey to Unlock the Hidden Gems of the Distant Universe}},
  journal = {\apjs},
  year = {2026},
  volume = {287},
  number = {2},
  pages = {51},
  doi = {10.3847/1538-4365/aea979},
  archivePrefix = {arXiv},
  eprint = {2507.19706},
  primaryClass = {astro-ph.GA}
}

@article{AntwiDanso2025Sleeper,
  author = {Antwi-Danso, Jacqueline and Muzzin, Adam and Robbins, Luke and others},
  title = {{An Ancient Descendant of the First Galaxies}},
  journal = {arXiv e-prints},
  year = {2025},
  pages = {arXiv:2512.03154},
  doi = {10.48550/arXiv.2512.03154},
  archivePrefix = {arXiv},
  eprint = {2512.03154},
  primaryClass = {astro-ph.GA}
}

@article{Chabrier2003,
  author = {Chabrier, Gilles},
  title = {{Galactic Stellar and Substellar Initial Mass Function}},
  journal = {\pasp},
  year = {2003},
  volume = {115},
  pages = {763--795},
  doi = {10.1086/376392},
  archivePrefix = {arXiv},
  eprint = {astro-ph/0304382},
  primaryClass = {astro-ph.GA}
}

@article{Hinshaw2013,
  author = {Hinshaw, G. and Larson, D. and Komatsu, E. and others},
  title = {{Nine-Year Wilkinson Microwave Anisotropy Probe (WMAP) Observations: Cosmological Parameter Results}},
  journal = {\apjs},
  year = {2013},
  volume = {208},
  pages = {19},
  doi = {10.1088/0067-0049/208/2/19},
  archivePrefix = {arXiv},
  eprint = {1212.5226},
  primaryClass = {astro-ph.CO}
}

@article{Oke1974,
  author = {Oke, J. B.},
  title = {{Absolute Spectral Energy Distributions for White Dwarfs}},
  journal = {\apjs},
  year = {1974},
  volume = {27},
  pages = {21--35},
  doi = {10.1086/190287}
}

@misc{Dunlop2021,
  author = {Dunlop, James S.},
  title = {{PRIMER: Public Release IMaging for Extragalactic Research}},
  year = {2021},
  howpublished = {Principal investigator, JWST Cycle 1 GO Program 1837},
  url = {https://www.stsci.edu/jwst-program-info/download/jwst/pdf/1837/}
}

@article{Grogin2011,
  author = {Grogin, Norman A. and Kocevski, Dale D. and Faber, S. M. and others},
  title = {{CANDELS: The Cosmic Assembly Near-infrared Deep Extragalactic Legacy Survey}},
  journal = {\apjs},
  year = {2011},
  volume = {197},
  pages = {35},
  doi = {10.1088/0067-0049/197/2/35},
  archivePrefix = {arXiv},
  eprint = {1105.3753},
  primaryClass = {astro-ph.CO}
}

@article{Koekemoer2011,
  author = {Koekemoer, Anton M. and Faber, S. M. and Ferguson, Henry C. and others},
  title = {{CANDELS: The Cosmic Assembly Near-infrared Deep Extragalactic Legacy Survey---The Hubble Space Telescope Observations, Imaging Data Products, and Mosaics}},
  journal = {\apjs},
  year = {2011},
  volume = {197},
  pages = {36},
  doi = {10.1088/0067-0049/197/2/36},
  archivePrefix = {arXiv},
  eprint = {1105.3754},
  primaryClass = {astro-ph.CO}
}

@article{Cutler_2026,
  author = {Cutler, Sam E. and Robbins, Luke and Marchesini, Danilo and others},
  title = {{Toward Unbreaking the Universe: MINERVA Measurements of Color Gradients in Massive Quiescent Galaxies Can Help Ease Too-Early Star Formation Tensions}},
  journal = {\apjl},
  year = {2026},
  volume = {1008},
  pages = {L11},
  doi = {10.3847/2041-8213/ae960c},
  archivePrefix = {arXiv},
  eprint = {2606.02698},
  primaryClass = {astro-ph.GA}
}

@article{Weaver2024,
  author = {Weaver, John R. and Cutler, Sam E. and Pan, Richard and others},
  title = {{The UNCOVER Survey: A First-look HST+JWST Catalog of 60,000 Galaxies near A2744 and beyond}},
  journal = {\apjs},
  year = {2024},
  volume = {270},
  pages = {7},
  doi = {10.3847/1538-4365/ad07e0},
  archivePrefix = {arXiv},
  eprint = {2301.02671},
  primaryClass = {astro-ph.GA}
}

@article{Cutler2024,
  author = {Cutler, Sam E. and Whitaker, Katherine E. and Weaver, John R. and others},
  title = {{Two Distinct Classes of Quiescent Galaxies at Cosmic Noon Revealed by JWST PRIMER and UNCOVER}},
  journal = {\apjl},
  year = {2024},
  volume = {967},
  pages = {L23},
  doi = {10.3847/2041-8213/ad464c},
  archivePrefix = {arXiv},
  eprint = {2312.15012},
  primaryClass = {astro-ph.GA}
}

@article{prospector2021,
  author = {Johnson, Benjamin D. and Leja, Joel and Conroy, Charlie and Speagle, Joshua S.},
  title = {{Stellar Population Inference with Prospector}},
  journal = {\apjs},
  year = {2021},
  volume = {254},
  pages = {22},
  doi = {10.3847/1538-4365/abef67},
  archivePrefix = {arXiv},
  eprint = {2012.01426},
  primaryClass = {astro-ph.IM}
}

@article{fsps2009,
  author = {Conroy, Charlie and Gunn, James E. and White, Martin},
  title = {{The Propagation of Uncertainties in Stellar Population Synthesis Modeling. I. The Relevance of Uncertain Aspects of Stellar Evolution and the Initial Mass Function to the Derived Physical Properties of Galaxies}},
  journal = {\apj},
  year = {2009},
  volume = {699},
  pages = {486},
  doi = {10.1088/0004-637X/699/1/486},
  archivePrefix = {arXiv},
  eprint = {0809.4261}
}

@article{fsps2010a,
  author = {Conroy, Charlie and White, Martin and Gunn, James E.},
  title = {{The Propagation of Uncertainties in Stellar Population Synthesis Modeling. II. The Challenge of Comparing Galaxy Evolution Models to Observations}},
  journal = {\apj},
  year = {2010},
  volume = {708},
  pages = {58},
  doi = {10.1088/0004-637X/708/1/58},
  archivePrefix = {arXiv},
  eprint = {0904.0002}
}

@article{fsps2010b,
  author = {Conroy, Charlie and Gunn, James E.},
  title = {{The Propagation of Uncertainties in Stellar Population Synthesis Modeling. III. Model Calibration, Comparison, and Evaluation}},
  journal = {\apj},
  year = {2010},
  volume = {712},
  pages = {833},
  doi = {10.1088/0004-637X/712/2/833},
  archivePrefix = {arXiv},
  eprint = {0911.3151}
}

@article{mist2016a,
  author = {Choi, Jieun and Dotter, Aaron and Conroy, Charlie and Cantiello, Matteo and Paxton, Bill and Johnson, Benjamin D.},
  title = {{MESA Isochrones and Stellar Tracks (MIST). I. Solar-scaled Models}},
  journal = {\apj},
  year = {2016},
  volume = {823},
  pages = {102},
  doi = {10.3847/0004-637X/823/2/102},
  archivePrefix = {arXiv},
  eprint = {1604.08592},
  primaryClass = {astro-ph.SR}
}

@article{mist2016b,
  author = {Dotter, Aaron},
  title = {{MESA Isochrones and Stellar Tracks (MIST) 0: Methods for the Construction of Stellar Isochrones}},
  journal = {\apjs},
  year = {2016},
  volume = {222},
  pages = {8},
  doi = {10.3847/0067-0049/222/1/8},
  archivePrefix = {arXiv},
  eprint = {1601.05144},
  primaryClass = {astro-ph.SR}
}

@article{2019ConroyC3K,
  author = {Conroy, Charlie and Naidu, Rohan P. and Zaritsky, Dennis and Bonaca, Ana and Cargile, Phillip and Johnson, Benjamin D. and Caldwell, Nelson},
  title = {{Resolving the Metallicity Distribution of the Stellar Halo with the H3 Survey}},
  journal = {\apj},
  year = {2019},
  volume = {887},
  pages = {237},
  doi = {10.3847/1538-4357/ab5710},
  archivePrefix = {arXiv},
  eprint = {1909.02007}
}

@article{Wang_2023,
  author = {Wang, Bingjie and Leja, Joel and Bezanson, Rachel and Johnson, Benjamin D. and Khullar, Gourav and Labb{\'e}, Ivo and Price, Sedona H. and Weaver, John R. and Whitaker, Katherine E.},
  title = {{Inferring More from Less: Prospector as a Photometric Redshift Engine in the Era of JWST}},
  journal = {\apjl},
  year = {2023},
  volume = {944},
  pages = {L58},
  doi = {10.3847/2041-8213/acba99},
  archivePrefix = {arXiv},
  eprint = {2302.08486},
  primaryClass = {astro-ph.GA}
}

@article{Kriek_2013,
  author = {Kriek, Mariska and Conroy, Charlie},
  title = {{The Dust Attenuation Law in Distant Galaxies: Evidence for Variation with Spectral Type}},
  journal = {\apjl},
  year = {2013},
  volume = {775},
  pages = {L16},
  doi = {10.1088/2041-8205/775/1/L16},
  archivePrefix = {arXiv},
  eprint = {1308.1099},
  primaryClass = {astro-ph.GA}
}

@article{Leja_2019,
  author = {Leja, Joel and Carnall, Adam C. and Johnson, Benjamin D. and Conroy, Charlie and Speagle, Joshua S.},
  title = {{How to Measure Galaxy Star Formation Histories. II. Nonparametric Models}},
  journal = {\apj},
  year = {2019},
  volume = {876},
  pages = {3},
  doi = {10.3847/1538-4357/ab133c},
  archivePrefix = {arXiv},
  eprint = {1811.03637},
  primaryClass = {astro-ph.GA}
}

@article{Speagle2020,
  author = {Speagle, Joshua S.},
  title = {{dynesty: a dynamic nested sampling package for estimating Bayesian posteriors and evidences}},
  journal = {\mnras},
  year = {2020},
  volume = {493},
  pages = {3132--3158},
  doi = {10.1093/mnras/staa278},
  archivePrefix = {arXiv},
  eprint = {1904.02180},
  primaryClass = {astro-ph.IM}
}

@article{Looser2024,
  author = {Looser, Tobias J. and D'Eugenio, Francesco and Maiolino, Roberto and others},
  title = {{A recently quenched galaxy 700 million years after the Big Bang}},
  journal = {Nature},
  year = {2024},
  volume = {629},
  pages = {53--58},
  doi = {10.1038/s41586-024-07227-0},
  archivePrefix = {arXiv},
  eprint = {2302.14155},
  primaryClass = {astro-ph.GA}
}

@article{Witten2025,
  author = {Witten, Callum and McClymont, William and Laporte, Nicolas and Roberts-Borsani, Guido and Sijacki, Debora and Tacchella, Sandro and Simmonds, Charlotte and Katz, Harley and Ellis, Richard S and Witstok, Joris and Maiolino, Roberto and Ji, Xihan and Hayes, Billy R and Looser, Tobias J and D'Eugenio, Francesco},
  title = {{Rising from the ashes: evidence of old stellar populations and rejuvenation events in the very early Universe}},
  journal = {\mnras},
  year = {2025},
  month = {02},
  volume = {537},
  number = {1},
  pages = {112--126},
  doi = {10.1093/mnras/staf001},
  archivePrefix = {arXiv},
  eprint = {2407.07937}
}

@article{Carnall2023Density,
  author = {Carnall, Adam C. and McLeod, Derek J. and McLure, Ross J. and others},
  title = {{A surprising abundance of massive quiescent galaxies at $3<z<5$ in the first data from JWST CEERS}},
  journal = {\mnras},
  year = {2023},
  volume = {520},
  pages = {3974--3985},
  doi = {10.1093/mnras/stad369},
  archivePrefix = {arXiv},
  eprint = {2208.00986},
  primaryClass = {astro-ph.GA}
}

@article{Alberts2023,
  author = {Alberts, Stacey and Williams, Christina C. and Helton, Jakob M. and others},
  title = {{To High Redshift and Low Mass: Exploring the Emergence of Quenched Galaxies and Their Environments at $3<z<6$ in the Ultra-deep JADES MIRI F770W Parallel}},
  journal = {\apj},
  year = {2024},
  volume = {975},
  pages = {85},
  doi = {10.3847/1538-4357/ad66cc},
  archivePrefix = {arXiv},
  eprint = {2312.12207},
  primaryClass = {astro-ph.GA}
}

@article{Gehrels1986,
  author = {Gehrels, N.},
  title = {{Confidence Limits for Small Numbers of Events in Astrophysical Data}},
  journal = {\apj},
  year = {1986},
  volume = {303},
  pages = {336--346},
  doi = {10.1086/164079}
}

@article{2013A&A...558A..33A,
  author = {{Astropy Collaboration} and Robitaille, Thomas P. and Tollerud, Erik J. and others},
  title = {{Astropy: A community Python package for astronomy}},
  journal = {\aap},
  year = {2013},
  volume = {558},
  pages = {A33},
  doi = {10.1051/0004-6361/201322068},
  archivePrefix = {arXiv},
  eprint = {1307.6212},
  primaryClass = {astro-ph.IM}
}

@article{2018AJ....156..123A,
  author = {{Astropy Collaboration} and Price-Whelan, Adrian M. and Sip{\H{o}}cz, Brigitta M. and others},
  title = {{The Astropy Project: Building an Open-science Project and Status of the v2.0 Core Package}},
  journal = {\aj},
  year = {2018},
  volume = {156},
  pages = {123},
  doi = {10.3847/1538-3881/aabc4f},
  archivePrefix = {arXiv},
  eprint = {1801.02634},
  primaryClass = {astro-ph.IM}
}

@article{2022ApJ...935..167A,
  author = {{Astropy Collaboration} and Price-Whelan, Adrian M. and Lim, Pey Lian and others},
  title = {{The Astropy Project: Sustaining and Growing a Community-oriented Open-source Project and the Latest Major Release (v5.0) of the Core Package}},
  journal = {\apj},
  year = {2022},
  volume = {935},
  pages = {167},
  doi = {10.3847/1538-4357/ac7c74},
  archivePrefix = {arXiv},
  eprint = {2206.14220},
  primaryClass = {astro-ph.IM}
}

@article{1996A&AS..117..393B,
  author = {Bertin, E. and Arnouts, S.},
  title = {{SExtractor: Software for source extraction}},
  journal = {\aaps},
  year = {1996},
  volume = {117},
  pages = {393--404},
  doi = {10.1051/aas:1996164}
}

@article{Moster2011,
  author = {Moster, Benjamin P. and Somerville, Rachel S. and Newman, Jeffrey A. and Rix, Hans-Walter},
  title = {{A Cosmic Variance Cookbook}},
  journal = {\apj},
  year = {2011},
  volume = {731},
  pages = {113},
  doi = {10.1088/0004-637X/731/2/113},
  archivePrefix = {arXiv},
  eprint = {1001.1737},
  primaryClass = {astro-ph.CO}
}

@article{Baker2025,
  author = {Baker, William M. and Valentino, Francesco and Lagos, Claudia del P. and Ito, Kei and Jespersen, Christian Kragh and Gottumukkala, Rashmi and Hjorth, Jens and Langeroodi, Danial and Sedgewick, Aidan},
  title = {{Exploring over 700 massive quiescent galaxies at $z=2$--7: Demographics and stellar mass functions}},
  journal = {\aap},
  year = {2025},
  volume = {702},
  pages = {A270},
  doi = {10.1051/0004-6361/202555829},
  archivePrefix = {arXiv},
  eprint = {2506.04119},
  primaryClass = {astro-ph.GA}
}

@article{Stevenson2026,
  author = {Stevenson, Struan D. and Carnall, Adam C. and Leung, Ho-Hin and others},
  title = {{PRIMER and JADES reveal an abundance of massive quiescent galaxies at $2<z<5$}},
  journal = {\mnras},
  year = {2026},
  volume = {545},
  pages = {staf2087},
  doi = {10.1093/mnras/staf2087},
  archivePrefix = {arXiv},
  eprint = {2509.06913},
  primaryClass = {astro-ph.GA}
}

@article{Nanayakkara2025,
  author = {Nanayakkara, Themiya and Glazebrook, Karl and Schreiber, Corentin and others},
  title = {{The Formation Histories of Massive and Quiescent Galaxies in the $3<z<4.5$ Universe}},
  journal = {\apj},
  year = {2025},
  volume = {981},
  pages = {78},
  doi = {10.3847/1538-4357/ada6ac},
  archivePrefix = {arXiv},
  eprint = {2410.02076},
  primaryClass = {astro-ph.GA}
}

@article{Zhang2026,
  author = {Zhang, Yunchong and de Graaff, Anna and Setton, David J. and others},
  title = {{RUBIES Spectroscopically Confirms the High Number Density of Quiescent Galaxies from $2<z<5$}},
  journal = {\apj},
  year = {2026},
  volume = {997},
  pages = {252},
  doi = {10.3847/1538-4357/ae24e1},
  archivePrefix = {arXiv},
  eprint = {2508.08577},
  primaryClass = {astro-ph.GA}
}

@article{ChandroGomez2026,
  author = {Chandro-G{\'o}mez, {\'A}ngel and Lagos, Claudia del P. and Power, Chris and Baker, William M. and others},
  title = {{Unveiling the population of massive quenched galaxies at $z\geq2$ in the COLIBRE simulations -- I. Galaxy demographics}},
  journal = {\mnras},
  year = {2026},
  volume = {552},
  pages = {stag1481},
  doi = {10.1093/mnras/stag1481},
  archivePrefix = {arXiv},
  eprint = {2512.16208},
  primaryClass = {astro-ph.GA}
}

@article{Schaye2026COLIBRE,
  author = {Schaye, Joop and Chaikin, Evgenii and Schaller, Matthieu and others},
  title = {{The COLIBRE project: cosmological hydrodynamical simulations of galaxy formation and evolution}},
  journal = {\mnras},
  year = {2026},
  volume = {548},
  pages = {stag375},
  doi = {10.1093/mnras/stag375},
  archivePrefix = {arXiv},
  eprint = {2508.21126}
}

@article{Schaye2015,
  author = {Schaye, Joop and Crain, Robert A. and Bower, Richard G. and others},
  title = {{The EAGLE project: simulating the evolution and assembly of galaxies and their environments}},
  journal = {\mnras},
  year = {2015},
  volume = {446},
  pages = {521--554},
  doi = {10.1093/mnras/stu2058},
  archivePrefix = {arXiv},
  eprint = {1407.7040},
  primaryClass = {astro-ph.GA}
}

@article{Crain2015,
  author = {Crain, Robert A. and Schaye, Joop and Bower, Richard G. and others},
  title = {{The EAGLE simulations of galaxy formation: calibration of subgrid physics and model variations}},
  journal = {\mnras},
  year = {2015},
  volume = {450},
  pages = {1937--1961},
  doi = {10.1093/mnras/stv725},
  archivePrefix = {arXiv},
  eprint = {1501.01311}
}

@article{Lacey2016,
  author = {Lacey, Cedric G. and Baugh, Carlton M. and Frenk, Carlos S. and others},
  title = {{A unified multiwavelength model of galaxy formation}},
  journal = {\mnras},
  year = {2016},
  volume = {462},
  pages = {3854--3911},
  doi = {10.1093/mnras/stw1888},
  archivePrefix = {arXiv},
  eprint = {1509.08473}
}

@article{Lagos2018,
  author = {Lagos, Claudia del P. and Tobar, Rodrigo J. and Robotham, Aaron S. G. and Obreschkow, Danail and Mitchell, Peter D. and Power, Chris and Elahi, Pascal J.},
  title = {{Shark: introducing an open source, free, and flexible semi-analytic model of galaxy formation}},
  journal = {\mnras},
  year = {2018},
  volume = {481},
  pages = {3573--3603},
  doi = {10.1093/mnras/sty2440},
  archivePrefix = {arXiv},
  eprint = {1807.11180}
}

@article{Lagos2024,
  author = {Lagos, Claudia del P. and Bravo, Mat{\'i}as and Tobar, Rodrigo and others},
  title = {{Quenching massive galaxies across cosmic time with the semi-analytic model SHARK v2.0}},
  journal = {\mnras},
  year = {2024},
  volume = {531},
  pages = {3551--3578},
  doi = {10.1093/mnras/stae1024},
  archivePrefix = {arXiv},
  eprint = {2309.02310},
  primaryClass = {astro-ph.GA}
}

@article{Dave2019,
  author = {Dav{\'e}, Romeel and Angl{\'e}s-Alc{\'a}zar, Daniel and Narayanan, Desika and Li, Qi and Rafieferantsoa, Mika H. and Appleby, Sarah},
  title = {{SIMBA: Cosmological simulations with black hole growth and feedback}},
  journal = {\mnras},
  year = {2019},
  volume = {486},
  pages = {2827--2849},
  doi = {10.1093/mnras/stz937},
  archivePrefix = {arXiv},
  eprint = {1901.10203},
  primaryClass = {astro-ph.GA}
}

@article{Pillepich2018,
  author = {Pillepich, Annalisa and Nelson, Dylan and Hernquist, Lars and others},
  title = {{First results from the IllustrisTNG simulations: the stellar mass content of groups and clusters of galaxies}},
  journal = {\mnras},
  year = {2018},
  volume = {475},
  pages = {648--675},
  doi = {10.1093/mnras/stx3112},
  archivePrefix = {arXiv},
  eprint = {1707.03406},
  primaryClass = {astro-ph.GA}
}

@article{Jespersen2025,
  author = {Jespersen, Christian Kragh and Steinhardt, Charles L. and Somerville, Rachel S. and Lovell, Christopher C.},
  title = {{On the Significance of Rare Objects at High Redshift: The Impact of Cosmic Variance}},
  journal = {\apj},
  year = {2025},
  volume = {982},
  pages = {23},
  doi = {10.3847/1538-4357/adb422},
  archivePrefix = {arXiv},
  eprint = {2403.00050},
  primaryClass = {astro-ph.GA}
}

@article{Lovell2023EVS,
  author = {Lovell, Christopher C. and Harrison, Ian and Harikane, Yuichi and Tacchella, Sandro and Wilkins, Stephen M.},
  title = {{Extreme value statistics of the halo and stellar mass distributions at high redshift: are JWST results in tension with $\Lambda$CDM?}},
  journal = {\mnras},
  year = {2023},
  volume = {518},
  pages = {2511--2520},
  doi = {10.1093/mnras/stac3224},
  archivePrefix = {arXiv},
  eprint = {2208.10479},
  primaryClass = {astro-ph.GA}
}

@article{UncoverSPS,
  author = {{Wang}, Bingjie and {Leja}, Joel and {Labb{\'e}}, Ivo and {Bezanson}, Rachel and {Whitaker}, Katherine E. and {Brammer}, Gabriel and {Furtak}, Lukas J. and {Weaver}, John R. and {Price}, Sedona H. and {Zitrin}, Adi and {Atek}, Hakim and {Coe}, Dan and {Cutler}, Sam E. and {Dayal}, Pratika and {van Dokkum}, Pieter and {Feldmann}, Robert and {Marchesini}, Danilo and {Franx}, Marijn and {F{\"o}rster Schreiber}, Natascha and {Fujimoto}, Seiji and {Geha}, Marla and {Glazebrook}, Karl and {de Graaff}, Anna and {Greene}, Jenny E. and {Juneau}, St{\'e}phanie and {Kassin}, Susan and {Kriek}, Mariska and {Khullar}, Gourav and {Maseda}, Michael and {Mowla}, Lamiya A. and {Muzzin}, Adam and {Nanayakkara}, Themiya and {Nelson}, Erica J. and {Oesch}, Pascal A. and {Pacifici}, Camilla and {Pan}, Richard and {Papovich}, Casey and {Setton}, David J. and {Shapley}, Alice E. and {Smit}, Renske and {Stefanon}, Mauro and {Suess}, Katherine A. and {Taylor}, Edward N. and {Williams}, Christina C.},
  title = {{The UNCOVER Survey: A First-look HST+JWST Catalog of Galaxy Redshifts and Stellar Population Properties Spanning 0.2 {\ensuremath{\lesssim}} z {\ensuremath{\lesssim}} 15}},
  journal = {\apjs},
  year = {2024},
  month = {jan},
  volume = {270},
  number = {1},
  pages = {12},
  doi = {10.3847/1538-4365/ad0846},
  archivePrefix = {arXiv},
  eprint = {2310.01276},
  primaryClass = {astro-ph.GA}
}

@article{McConachie2026Ruins,
  author = {McConachie, Ian and Antwi-Danso, Jacqueline and Chang, Wenjun and Cooper, M. C. and Edward, Adit and Forrest, Ben and Gomez, Percy and Lei, Han and Lewis, Zach J. and Marchesini, Danilo and Maseda, Michael V. and Muzzin, Adam and Noble, Allison and Stawinski, Stephanie M. Urbano and Webb, Tracy and Wilson, Gillian and Wisz, M. E.},
  title = {{Excavating the Ruins: An Ancient z = 2.675 Galaxy Which Formed in the First 500 Myr}},
  journal = {\apj},
  year = {2026},
  month = {apr},
  volume = {1002},
  number = {1},
  pages = {74},
  publisher = {The American Astronomical Society},
  doi = {10.3847/1538-4357/ae5233},
  archivePrefix = {arXiv},
  eprint = {2508.05752}
}

@article{Sarrouh_2024,
  author = {Sarrouh, Ghassan T. E. and Muzzin, Adam and Iyer, Kartheik G. and Mowla, Lamiya and Withers, Sunna and Martis, Nicholas S. and Abraham, Roberto and Asada, Yoshihisa and Brada{\v{c}}, Maru{\v{s}}a and Brammer, Gabriel B. and Desprez, Guillaume and Estrada-Carpenter, Vince and Matharu, Jasleen and Noirot, Ga{\"{e}}l and Sawicki, Marcin and Strait, Victoria and Willott, Chris J. and Zabl, Johannes},
  title = {{Exposing Line Emission: The Systematic Differences of Measuring Galaxy Stellar Masses with JWST NIRCam Medium versus Wide Band Photometry}},
  journal = {\apjl},
  year = {2024},
  month = {may},
  volume = {967},
  number = {1},
  pages = {L17},
  publisher = {The American Astronomical Society},
  doi = {10.3847/2041-8213/ad43e8}
}

@misc{photutils2025,
  author = {{Bradley}, Larry and {Sip{\H{o}}cz}, Brigitta and {Robitaille}, Thomas and {Tollerud}, Erik and {Vin{\'\i}cius}, Z{\'e} and {Deil}, Christoph and {Barbary}, Kyle and {Wilson}, Tom J and {Busko}, Ivo and {Donath}, Axel and {G{\"u}nther}, Hans Moritz and {Cara}, Mihai and {Lim}, P.~L. and {Me{\ss}linger}, Sebastian and {Conseil}, Simon and {Droettboom}, Michael and {Bostroem}, Azalee and {Bray}, E.~M. and {Andersen Bratholm}, Lars and {Burnett}, Zach and {Jamieson}, William and {Ginsburg}, Adam and {Taranu}, Dan and {Barentsen}, Geert and {Craig}, Matt and {Morris}, Brett M. and {Perrin}, Marshall and {Rathi}, Shivangee},
  title = {{astropy/photutils: 2.3.0}},
  year = {2025},
  month = {sep},
  publisher = {Zenodo},
  version = {2.3.0},
  doi = {10.5281/zenodo.17129028}
}

@misc{grizli,
  author = {Brammer, Gabriel},
  title = {{grizli}},
  year = {2023},
  month = {sep},
  publisher = {Zenodo},
  version = {v1.9.11},
  doi = {10.5281/zenodo.8370018}
}

@article{scipy2020,
  author = {Virtanen, Pauli and Gommers, Ralf and Oliphant, Travis E. and Haberland, Matt and Reddy, Tyler and Cournapeau, David and Burovski, Evgeni and Peterson, Pearu and Weckesser, Warren and Bright, Jonathan and {van der Walt}, St{\'e}fan J. and Brett, Matthew and Wilson, Joshua and Millman, K. Jarrod and Mayorov, Nikolay and Nelson, Andrew R. J. and Jones, Eric and Kern, Robert and Larson, Eric and Carey, C J and Polat, {\.I}lhan and Feng, Yu and Moore, Eric W. and {VanderPlas}, Jake and Laxalde, Denis and Perktold, Josef and Cimrman, Robert and Henriksen, Ian and Quintero, E. A. and Harris, Charles R. and Archibald, Anne M. and Ribeiro, Ant{\^o}nio H. and Pedregosa, Fabian and {van Mulbregt}, Paul and {SciPy 1.0 Contributors}},
  title = {{{SciPy} 1.0: Fundamental Algorithms for Scientific Computing in Python}},
  journal = {Nature Methods},
  year = {2020},
  volume = {17},
  pages = {261--272},
  doi = {10.1038/s41592-019-0686-2}
}

@article{numpy2011,
  author = {S. {van der Walt} and S. C. {Colbert} and G. {Varoquaux}},
  title = {{The NumPy Array: A Structure for Efficient Numerical Computation}},
  journal = {Computing in Science \& Engineering},
  year = {2011},
  volume = {13},
  number = {2},
  pages = {22--30},
  doi = {10.1109/MCSE.2011.37},
  archivePrefix = {arXiv},
  eprint = {1102.1523}
}

@article{matplotlib2007,
  author = {J. D. {Hunter}},
  title = {{Matplotlib: A 2D Graphics Environment}},
  journal = {Computing in Science \& Engineering},
  year = {2007},
  volume = {9},
  number = {3},
  pages = {90--95},
  doi = {10.1109/MCSE.2007.55}
}

@book{Gonzaga2012,
  title = {{The DrizzlePac Handbook}},
  year = {2012},
  address = {Baltimore, MD},
  publisher = {Space Telescope Science Institute},
  editor = {{Gonzaga}, S. and {Hack}, W. and {Fruchter}, A. and {Mack}, J.},
  edition = {1.0},
  url = {https://ui.adsabs.harvard.edu/abs/2012drzp.book.....G}
}

@article{Iyer_2019,
  author = {Iyer, Kartheik G. and Gawiser, Eric and Faber, Sandra M. and Ferguson, Henry C. and Kartaltepe, Jeyhan and Koekemoer, Anton M. and Pacifici, Camilla and Somerville, Rachel S.},
  title = {{Nonparametric Star Formation History Reconstruction with Gaussian Processes. I. Counting Major Episodes of Star Formation}},
  journal = {\apj},
  year = {2019},
  month = {jul},
  volume = {879},
  number = {2},
  pages = {116},
  publisher = {The American Astronomical Society},
  doi = {10.3847/1538-4357/ab2052},
  archivePrefix = {arXiv},
  eprint = {1901.02877}
}

@article{Quadri2007AJ,
  author = {{Quadri}, Ryan and {Marchesini}, Danilo and {van Dokkum}, Pieter and {Gawiser}, Eric and {Franx}, Marijn and {Lira}, Paulina and {Rudnick}, Gregory and {Urry}, C. Megan and {Maza}, Jos{\'e} and {Kriek}, Mariska and {Barrientos}, L. Felipe and {Blanc}, Guillermo A. and {Castander}, Francisco J. and {Christlein}, Daniel and {Coppi}, Paolo S. and {Hall}, Patrick B. and {Herrera}, David and {Infante}, Leopoldo and {Taylor}, Edward N. and {Treister}, Ezequiel and {Willis}, Jon P.},
  title = {{The Multiwavelength Survey by Yale-Chile (MUSYC): Deep Near-Infrared Imaging and the Selection of Distant Galaxies}},
  journal = {\aj},
  year = {2007},
  month = {sep},
  volume = {134},
  number = {3},
  pages = {1103--1117},
  doi = {10.1086/520330},
  archivePrefix = {arXiv},
  eprint = {astro-ph/0612612},
  primaryClass = {astro-ph}
}

@article{Boucaud2016,
  author = {{Boucaud}, A. and {Bocchio}, M. and {Abergel}, A. and {Orieux}, F. and {Dole}, H. and {Hadj-Youcef}, M.~A.},
  title = {{Convolution kernels for multi-wavelength imaging}},
  journal = {\aap},
  year = {2016},
  month = {dec},
  volume = {596},
  pages = {A63},
  doi = {10.1051/0004-6361/201629080},
  archivePrefix = {arXiv},
  eprint = {1609.02006},
  primaryClass = {astro-ph.IM}
}

@article{Kron1980,
  author = {{Kron}, R.~G.},
  title = {{Photometry of a complete sample of faint galaxies.}},
  journal = {\apjs},
  year = {1980},
  month = {jun},
  volume = {43},
  pages = {305--325},
  doi = {10.1086/190669}
}

@article{Labbe2003,
  author = {{Labb{\'e}}, Ivo and {Franx}, Marijn and {Rudnick}, Gregory and {F{\"o}rster Schreiber}, Natascha M. and {Rix}, Hans-Walter and {Moorwood}, Alan and {van Dokkum}, Pieter G. and {van der Werf}, Paul and {R{\"o}ttgering}, Huub and {van Starkenburg}, Lottie and {van de Wel}, Arjen and {Kuijken}, Konrad and {Daddi}, Emanuele},
  title = {{Ultradeep Near-Infrared ISAAC Observations of the Hubble Deep Field South: Observations, Reduction, Multicolor Catalog, and Photometric Redshifts}},
  journal = {\aj},
  year = {2003},
  month = {mar},
  volume = {125},
  number = {3},
  pages = {1107--1123},
  doi = {10.1086/346140},
  archivePrefix = {arXiv},
  eprint = {astro-ph/0212236},
  primaryClass = {astro-ph}
}

@article{Brammer2008,
  author = {{Brammer}, Gabriel B. and {van Dokkum}, Pieter G. and {Coppi}, Paolo},
  title = {{EAZY: A Fast, Public Photometric Redshift Code}},
  journal = {\apj},
  year = {2008},
  month = {oct},
  volume = {686},
  number = {2},
  pages = {1503--1513},
  doi = {10.1086/591786},
  archivePrefix = {arXiv},
  eprint = {0807.1533},
  primaryClass = {astro-ph}
}

@article{Larson2023,
  author = {Larson, Rebecca L. and Hutchison, Taylor A. and Bagley, Micaela and Finkelstein, Steven L. and Yung, L. Y. Aaron and Somerville, Rachel S. and Hirschmann, Michaela and Brammer, Gabriel and Holwerda, Benne W. and Papovich, Casey and Morales, Alexa M. and Wilkins, Stephen M.},
  title = {{Spectral Templates Optimal for Selecting Galaxies at z {\textgreater} 8 with the JWST}},
  journal = {\apj},
  year = {2023},
  volume = {958},
  number = {2},
  pages = {141},
  publisher = {IOP Publishing},
  doi = {10.3847/1538-4357/acfed4},
  url = {http://dx.doi.org/10.3847/1538-4357/acfed4},
  archivePrefix = {arXiv},
  eprint = {2211.10035}
}

@article{CANUCSDR1,
  author = {{Sarrouh}, Ghassan T.~E. and {Asada}, Yoshihisa and {Martis}, Nicholas S. and {Willott}, Chris J. and {Iyer}, Kartheik G. and {Noirot}, Ga{\"e}l and {Muzzin}, Adam and {Sawicki}, Marcin and {Brammer}, Gabriel and {Desprez}, Guillaume and {Rihtar{\v{s}}i{\v{c}}}, Gregor and {Zabl}, Johannes and {Abraham}, Roberto and {Brada{\v{c}}}, Maru{\v{s}}a and {Doyon}, Ren{\'e} and {Antwi-Danso}, Jacqueline and {Berek}, Samantha and {Brown}, Westley and {Estrada-Carpenter}, Vince and {Favaro}, Jeremy and {Felicioni}, Giordano and {Forrest}, Ben and {Gaspar}, Gaia and {Gould}, Katriona M.~L. and {Gledhill}, Rachel and {Harshan}, Anishya and {Jahan}, Nusrath and {Jagga}, Naadiyah and {Jude{\v{z}}}, Jon and {Marchesini}, Danilo and {Markov}, Vladan and {Matharu}, Jasleen and {MacFarland}, Shannon and {Merchant}, Maya and {M{\'e}rida}, Rosa M. and {Mowla}, Lamiya and {Myers}, Katherine and {Omori}, Kiyoaki C. and {Pacifici}, Camilla and {Ravindranath}, Swara and {Robbins}, Luke and {Strait}, Victoria and {Sok}, Visal and {Tan}, Vivian Yun Yan and {Tripodi}, Roberta and {Wilson}, Gillian and {Withers}, Sunna},
  title = {{CANUCS/Technicolor Data Release 1: Imaging, Photometry, Slit Spectroscopy, and Stellar Population Parameters}},
  journal = {\apjs},
  year = {2026},
  month = {jan},
  volume = {282},
  number = {1},
  pages = {3},
  doi = {10.3847/1538-4365/ae1611},
  archivePrefix = {arXiv},
  eprint = {2506.21685},
  primaryClass = {astro-ph.GA}
}

@article{calzetti,
  author = {{Calzetti}, Daniela and {Kinney}, Anne L. and {Storchi-Bergmann}, Thaisa},
  title = {{Dust Extinction of the Stellar Continua in Starburst Galaxies: The Ultraviolet and Optical Extinction Law}},
  journal = {\apj},
  year = {1994},
  month = {jul},
  volume = {429},
  pages = {582},
  doi = {10.1086/174346}
}

@article{Yamanaka2019,
  author = {Yamanaka, Satoshi and Yamada, Toru},
  title = {{The UV spectral slope $\beta$ and stellar population of most active star-forming galaxies at $z\sim4$}},
  journal = {Publications of the Astronomical Society of Japan},
  year = {2019},
  volume = {71},
  number = {3},
  pages = {51},
  doi = {10.1093/pasj/psz024},
  archivePrefix = {arXiv},
  eprint = {1904.01373}
}

@article{Jung2020,
  author = {Jung, Intae and Finkelstein, Steven L. and Dickinson, Mark and Hutchison, Taylor A. and Larson, Rebecca L. and Papovich, Casey and Pentericci, Laura and Straughn, Amber N. and Guo, Yicheng and Malhotra, Sangeeta and Rhoads, James and Song, Mimi and Tilvi, Vithal and Wold, Isak},
  title = {{Texas Spectroscopic Search for Ly$\alpha$ Emission at the End of Reionization. III. The Ly$\alpha$ Equivalent-width Distribution and Ionized Structures at $z>7$}},
  journal = {\apj},
  year = {2020},
  volume = {904},
  number = {2},
  pages = {144},
  doi = {10.3847/1538-4357/abbd44}
}

@article{Donnan2023,
  author = {Donnan, C. T. and McLeod, D. J. and Dunlop, J. S. and McLure, R. J. and Carnall, A. C. and Begley, R. and Cullen, F. and Hamadouche, M. L. and Bowler, R. A. A. and Magee, D. and McCracken, H. J. and Milvang-Jensen, B. and Moneti, A. and Targett, T.},
  title = {{The evolution of the galaxy UV luminosity function at redshifts $z\simeq8$--15 from deep JWST and ground-based near-infrared imaging}},
  journal = {\mnras},
  year = {2023},
  volume = {518},
  number = {4},
  pages = {6011--6040},
  doi = {10.1093/mnras/stac3472},
  archivePrefix = {arXiv},
  eprint = {2207.12356}
}

@article{Finkelstein2024,
  author = {Finkelstein, Steven L. and Leung, Gene C. K. and Bagley, Micaela B. and others},
  title = {{The Complete CEERS Early Universe Galaxy Sample: A Surprisingly Slow Evolution of the Space Density of Bright Galaxies at $z\sim8.5$--14.5}},
  journal = {\apjl},
  year = {2024},
  volume = {969},
  number = {1},
  pages = {L2},
  doi = {10.3847/2041-8213/ad4495},
  archivePrefix = {arXiv},
  eprint = {2311.04279}
}

@article{Suess2022,
  author = {{Suess}, Katherine A. and {Kriek}, Mariska and {Bezanson}, Rachel and {Greene}, Jenny E. and {Setton}, David and {Spilker}, Justin S. and {Feldmann}, Robert and {Goulding}, Andy D. and {Johnson}, Benjamin D. and {Leja}, Joel and {Narayanan}, Desika and {Hall-Hooper}, Khalil and {Hunt}, Qiana and {Lower}, Sidney and {Verrico}, Margaret},
  title = {{SQuIGG$\vec{L}$E: Studying Quenching in Intermediate-$z$ Galaxies---Gas, Angu$\vec{L}$ar Momentum, and Evolution}},
  journal = {\apj},
  year = {2022},
  month = {feb},
  volume = {926},
  number = {1},
  pages = {89},
  doi = {10.3847/1538-4357/ac404a},
  archivePrefix = {arXiv},
  eprint = {2111.14878},
  primaryClass = {astro-ph.GA}
}

@article{SalimNarayanan2020,
  author = {Salim, Samir and Narayanan, Desika},
  title = {{The Dust Attenuation Law in Galaxies}},
  journal = {\araa},
  year = {2020},
  volume = {58},
  pages = {529--575},
  doi = {10.1146/annurev-astro-032620-021933},
  archivePrefix = {arXiv},
  eprint = {2001.03181},
  primaryClass = {astro-ph.GA}
}

@article{DeVis2021,
  author = {{De Vis}, P. and Maddox, S. J. and Gomez, H. L. and Jones, A. P. and Dunne, L.},
  title = {{BEDE}: Bayesian estimates of dust evolution for nearby galaxies},
  journal = {\mnras},
  year = {2021},
  volume = {505},
  number = {3},
  pages = {3228--3246},
  doi = {10.1093/mnras/stab1604},
  archivePrefix = {arXiv},
  eprint = {2107.03382},
  primaryClass = {astro-ph.GA}
}

@article{Yung2024,
  author = {Yung, L. Y. Aaron and Somerville, Rachel S. and Finkelstein, Steven L. and Wilkins, Stephen M. and Gardner, Jonathan P.},
  title = {{Are the ultra-high-redshift galaxies at {$z > 10$} surprising in the context of standard galaxy formation models?}},
  journal = {\mnras},
  year = {2024},
  volume = {527},
  number = {3},
  pages = {5929--5948},
  doi = {10.1093/mnras/stad3484},
  archivePrefix = {arXiv},
  eprint = {2304.04348},
  primaryClass = {astro-ph.GA}
}

@article{miles2006,
  author = {{S{\'a}nchez-Bl{\'a}zquez}, P. and {Peletier}, R.~F. and {Jim{\'e}nez-Vicente}, J. and {Cardiel}, N. and {Cenarro}, A.~J. and {Falc{\'o}n-Barroso}, J. and {Gorgas}, J. and {Selam}, S. and {Vazdekis}, A.},
  title = {{Medium-resolution Isaac Newton Telescope library of empirical spectra}},
  journal = {\mnras},
  year = {2006},
  month = {sep},
  volume = {371},
  number = {2},
  pages = {703--718},
  doi = {10.1111/j.1365-2966.2006.10699.x},
  archivePrefix = {arXiv},
  eprint = {astro-ph/0607009},
  primaryClass = {astro-ph}
}

@article{Mitsuhashi2026,
  author = {Ikki Mitsuhashi and Katherine A. Suess and Joel Leja and Rachel Bezanson and Jenny E. Greene and Emilie Burnham and Gourav Khullar and Abby Mintz and Themiya Nanayakkara and Karl Glazebrook and Sedona H. Price and David J. Setton and Bingjie Wang and John R. Weaver and Hakim Atek and Pratika Dayal and Robert Feldmann and Seiji Fujimoto and Lukas J. Furtak and Brian Lorenz and {Porraz Barrera}, Natalia and Ivo Labbe and Gabriel Brammer and Sam E. Cutler and Richard Pan and Katherine E. Whitaker},
  title = {{UNCOVER/MegaScience Finds Uniform and Highly Bursty Star Formation at $3<z<9$, Consistent with the High-redshift UV Luminosity Function}},
  journal = {\apj},
  year = {2026},
  volume = {1012},
  number = {1},
  pages = {132},
  doi = {10.3847/1538-4357/aeb266},
  archivePrefix = {arXiv},
  eprint = {2601.16284},
  primaryClass = {astro-ph.GA}
}

@article{Mintz2026,
  author = {Mintz, Abby and Setton, David J. and Greene, Jenny E. and Leja, Joel and Wang, Bingjie and Burnham, Emilie and Suess, Katherine A. and Atek, Hakim and Bezanson, Rachel and Brammer, Gabriel and Cutler, Sam E. and Dayal, Pratika and Feldmann, Robert and Furtak, Lukas J. and Glazebrook, Karl and Khullar, Gourav and Kokorev, Vasily and Labb{\'e}, Ivo and Matthee, Jorryt and Maseda, Michael V. and Miller, Tim B. and Mitsuhashi, Ikki and Nanayakkara, Themiya and Pan, Richard and Price, Sedona H. and Weaver, John R. and Whitaker, Katherine E. and Wu, Belinda},
  title = {{Taking a Break at Cosmic Noon: Continuum-selected Low-mass Galaxies Require Long Burst Cycles}},
  journal = {\apj},
  year = {2026},
  month = {feb},
  volume = {998},
  number = {2},
  pages = {257},
  doi = {10.3847/1538-4357/ae328c},
  archivePrefix = {arXiv},
  eprint = {2506.16510},
  primaryClass = {astro-ph.GA}
}

@article{Merlin2025,
  author = {Merlin, Emiliano and Fortuni, Flaminia and Calabr{\`o}, Antonello and Castellano, Marco and Santini, Paola and Fontana, Adriano and Kimmig, Lucas C. and Shankar, Francesco and Napolitano, Lorenzo and Koekemoer, Anton M. and Lucas, Ray A. and Pacucci, Fabio and Cooper, Michael C. and Hirschmann, Michaela and P{\'e}rez-Gonz{\'a}lez, Pablo G. and Barro, Guillermo and Dickinson, Mark and Gandolfi, Giovanni and Paris, Diego and Grogin, Norman A. and Wang, Xin},
  title = {{Witnessing downsizing in the making: quiescent and breathing galaxies at the dawn of the Universe}},
  journal = {The Open Journal of Astrophysics},
  year = {2025},
  month = {nov},
  volume = {8},
  pages = {170},
  doi = {10.33232/001c.147267},
  archivePrefix = {arXiv},
  eprint = {2509.09764},
  primaryClass = {astro-ph.GA}
}

@article{Endsley2024,
  author = {Endsley, Ryan and Stark, Daniel P. and Whitler, Lily and Topping, Michael W. and Johnson, Benjamin D. and Robertson, Brant and Tacchella, Sandro and Alberts, Stacey and Baker, William M. and Bhatawdekar, Rachana and Boyett, Kristan and Bunker, Andrew J. and Cameron, Alex J. and Carniani, Stefano and Charlot, Stephane and Chen, Zuyi and Chevallard, Jacopo and Curtis-Lake, Emma and Danhaive, A. Lola and Egami, Eiichi and Eisenstein, Daniel J. and Hainline, Kevin and Helton, Jakob M. and Ji, Zhiyuan and Looser, Tobias J. and Maiolino, Roberto and Nelson, Erica and Pusk{\'a}s, D{\'a}vid and Rieke, George and Rieke, Marcia and Rix, Hans-Walter and Sandles, Lester and Saxena, Aayush and Simmonds, Charlotte and Smit, Renske and Sun, Fengwu and Williams, Christina C. and Willmer, Christopher N. A. and Willott, Chris and Witstok, Joris},
  title = {{The star-forming and ionizing properties of dwarf $z \sim 6$--$9$ galaxies in JADES: insights on bursty star formation and ionized bubble growth}},
  journal = {\mnras},
  year = {2024},
  month = {sep},
  volume = {533},
  number = {1},
  pages = {1111--1142},
  doi = {10.1093/mnras/stae1857},
  archivePrefix = {arXiv},
  eprint = {2306.05295},
  primaryClass = {astro-ph.GA}
}

@article{Looser2025,
  author = {Looser, Tobias J. and D'Eugenio, Francesco and Maiolino, Roberto and Tacchella, Sandro and Curti, Mirko and Arribas, Santiago and Baker, William M. and Baum, Stefi and Bonaventura, Nina and Boyett, Kristan and Bunker, Andrew J. and Carniani, Stefano and Charlot, Stephane and Chevallard, Jacopo and Curtis-Lake, Emma and Danhaive, A. Lola and Eisenstein, Daniel J. and de Graaff, Anna and Hainline, Kevin and Ji, Zhiyuan and Johnson, Benjamin D. and Kumari, Nimisha and Nelson, Erica and Parlanti, Eleonora and Rix, Hans-Walter and Robertson, Brant and Rodr{\'i}guez Del Pino, Bruno and Sandles, Lester and Scholtz, Jan and Smit, Renske and Stark, Daniel P. and {\"U}bler, Hannah and Williams, Christina C. and Willott, Chris and Witstok, Joris},
  title = {{JADES: Differing assembly histories of galaxies -- Observational evidence for bursty star formation histories and (mini-)quenching in the first billion years of the Universe}},
  journal = {\aap},
  year = {2025},
  month = {may},
  volume = {697},
  pages = {A88},
  doi = {10.1051/0004-6361/202347102},
  archivePrefix = {arXiv},
  eprint = {2306.02470},
  primaryClass = {astro-ph.GA}
}

@article{Pacifici2023,
  author = {Pacifici, Camilla and Iyer, Kartheik G. and Mobasher, Bahram and da Cunha, Elisabete and Acquaviva, Viviana and others},
  title = {{The Art of Measuring Physical Parameters in Galaxies: A Critical Assessment of Spectral Energy Distribution Fitting Techniques}},
  journal = {\apj},
  year = {2023},
  month = {feb},
  volume = {944},
  number = {2},
  pages = {141},
  doi = {10.3847/1538-4357/acacff},
  archivePrefix = {arXiv},
  eprint = {2212.01915},
  primaryClass = {astro-ph.GA}
}

@article{Perry2025,
  author = {Perry, Marissa N. and Taylor, Anthony J. and Ch{\'a}vez Ortiz, {\'O}scar A. and Finkelstein, Steven L. and Leung, Gene C. K. and Bagley, Micaela B. and Fern{\'a}ndez, Vital and Arrabal Haro, Pablo and Chworowsky, Katherine and Cleri, Nikko J. and Dickinson, Mark and Ellis, Richard S. and Kartaltepe, Jeyhan S. and Koekemoer, Anton M. and Pacucci, Fabio and Papovich, Casey and Pirzkal, Nor and Tacchella, Sandro},
  title = {{The Prevalence of Bursty Star Formation in Low-mass Galaxies at $z=1$--$7$ from H$\alpha$-to-UV Diagnostics}},
  journal = {\apj},
  year = {2025},
  volume = {994},
  number = {1},
  pages = {14},
  doi = {10.3847/1538-4357/ae102f},
  archivePrefix = {arXiv},
  eprint = {2510.05388},
  primaryClass = {astro-ph.GA}
}

@article{Pasha2023,
  author = {Imad Pasha and Tim B. Miller},
  title = {{pysersic: A Python package for determining galaxy structural properties via Bayesian inference, accelerated with jax}},
  journal = {Journal of Open Source Software},
  year = {2023},
  volume = {8},
  number = {89},
  pages = {5703},
  publisher = {The Open Journal},
  doi = {10.21105/joss.05703}
}

@article{McConachie2026Environments,
  author = {McConachie, Ian and de Graaff, Anna and Maseda, Michael V. and Leja, Joel and Zhang, Yunchong and Setton, David J. and Bezanson, Rachel and Boogaard, Leindert A. and Brammer, Gabriel and Cleri, Nikko J. and Cooper, Olivia R. and Glazebrook, Karl and Gottumukkala, Rashmi and Greene, Jenny E. and Goulding, Andy D. and Hirschmann, Michaela and Khullar, Gourav and Labbe, Ivo and Lewis, Zach and Matthee, Jorryt and Miller, Tim B. and Naidu, Rohan P. and Nanayakkara, Themiya and Nelson, Erica J. and Oesch, Pascal A. and Price, Sedona H. and Suess, Katherine A. and Wang, Bingjie and Whitaker, Katherine E. and Williams, Christina C.},
  title = {{Where Galaxies Go to Die: The Environments of Massive Quiescent Galaxies at $3<z<5$}},
  journal = {\apj},
  year = {2026},
  month = {nov},
  volume = {1011},
  number = {2},
  pages = {172},
  publisher = {The American Astronomical Society},
  doi = {10.3847/1538-4357/aea6b5},
  archivePrefix = {arXiv},
  eprint = {2510.25024}
}

@article{Ji2026,
  author = {Ji, Zhiyuan and Williams, Christina C. and Behroozi, Peter and Weibel, Andrea and Jespersen, Christian Kragh and Oesch, Pascal A. and Bezanson, Rachel and Whitaker, Katherine E. and Greene, Jenny E. and Brammer, Gabriel and Dayal, Pratika and Labb{\'{e}}, Ivo and Manning, Sinclaire M. and Rinaldi, Pierluigi and Xiao, Mengyuan and Zhang, Yunchong},
  title = {{PANORAMIC: The Dawn of Massive Quiescent Galaxies. I. Number Density and Cosmic Variance from 1000 arcmin$^2$ NIRCam Imaging}},
  journal = {\apj},
  year = {2026},
  month = {oct},
  volume = {1011},
  number = {1},
  pages = {46},
  publisher = {The American Astronomical Society},
  doi = {10.3847/1538-4357/aeaa36},
  archivePrefix = {arXiv},
  eprint = {2604.05022}
}

@article{Kocevski2025,
  author = {Kocevski, Dale D. and Finkelstein, Steven L. and Barro, Guillermo and Taylor, Anthony J. and Calabr{\`o}, Antonello and Laloux, Brivael and Buchner, Johannes and Trump, Jonathan R. and Leung, Gene C. K. and Yang, Guang and Dickinson, Mark and P{\'e}rez-Gonz{\'a}lez, Pablo G. and Pacucci, Fabio and Inayoshi, Kohei and Somerville, Rachel S. and McGrath, Elizabeth J. and Akins, Hollis B. and Bagley, Micaela B. and Bowler, Rebecca A. A. and Bisigello, Laura and Carnall, Adam and Casey, Caitlin M. and Cheng, Yingjie and Cleri, Nikko J. and Costantin, Luca and Cullen, Fergus and Davis, Kelcey and Donnan, Callum T. and Dunlop, James S. and Ellis, Richard S. and Ferguson, Henry C. and Fujimoto, Seiji and Fontana, Adriano and Giavalisco, Mauro and Grazian, Andrea and Grogin, Norman A. and Hathi, Nimish P. and Hirschmann, Michaela and Huertas-Company, Marc and Holwerda, Benne W. and Illingworth, Garth and Juneau, St{\'e}phanie and Kartaltepe, Jeyhan S. and Koekemoer, Anton M. and Li, Wenxiu and Lucas, Ray A. and Magee, Dan and Mason, Charlotte and McLeod, Derek J. and McLure, Ross J. and Napolitano, Lorenzo and Papovich, Casey and Pirzkal, Nor and Rodighiero, Giulia and Santini, Paola and Wilkins, Stephen M. and Yung, L. Y. Aaron},
  title = {{The Rise of Faint, Red Active Galactic Nuclei at {$z>4$}: A Sample of Little Red Dots in the {JWST} Extragalactic Legacy Fields}},
  journal = {\apj},
  year = {2025},
  volume = {986},
  number = {2},
  pages = {126},
  doi = {10.3847/1538-4357/adbc7d},
  archivePrefix = {arXiv},
  eprint = {2404.03576},
  primaryClass = {astro-ph.GA}
}

@article{ForemanMackey2013,
  author = {Foreman-Mackey, Daniel and Hogg, David W. and Lang, Dustin and Goodman, Jonathan},
  title = {{emcee}: The {MCMC} Hammer},
  journal = {\pasp},
  year = {2013},
  volume = {125},
  pages = {306--312},
  doi = {10.1086/670067},
  archivePrefix = {arXiv},
  eprint = {1202.3665},
  primaryClass = {astro-ph.IM}
}

@article{Chaikin2026,
  author = {Chaikin, Evgenii and Schaye, Joop and Schaller, Matthieu and Ploeckinger, Sylvia and Ben{\'{i}}tez-Llambay, Alejandro and Frenk, Carlos S and Hu{\v{s}}ko, Filip and McGibbon, Robert J and Richings, Alexander J and Trayford, James W},
  title = {{The evolution of the galaxy stellar mass function and star formation rates in the {COLIBRE} simulations from redshift 17 to 0}},
  journal = {\mnras},
  year = {2026},
  month = {06},
  volume = {548},
  number = {4},
  pages = {stag740},
  doi = {10.1093/mnras/stag740},
  archivePrefix = {arXiv},
  eprint = {2509.07960}
}

@misc{Johnson2021sedpy,
  author = {Johnson, Benjamin D.},
  title = {{bd-j/sedpy: sedpy v0.2.0}},
  year = {2021},
  month = {mar},
  publisher = {Zenodo},
  doi = {10.5281/zenodo.4582723}
}

@misc{c3d_prop,
  author = {{Kakiichi}, Koki and {Egami}, Eiichi and {Fan}, Xiaohui and {Lyu}, Jianwei and {Wang}, Feige and {Yang}, Jinyi and {Bechtel}, Shane and {Behroozi}, Peter and {Bosman}, Sarah E.~I. and {Cai}, Zheng and others},
  title = {{COSMOS-3D: A Legacy Spectroscopic/Imaging Survey of the Early Universe}},
  year = {2024},
  month = {feb},
  pages = {5893},
  howpublished = {JWST Proposal. Cycle 3, ID. \#5893},
  url = {https://www.stsci.edu/jwst-program-info/download/jwst/pdf/5893/}
}

@article{Casey_2023,
  author = {Casey, Caitlin M. and Kartaltepe, Jeyhan S. and Drakos, Nicole E. and Franco, Maximilien and Harish, Santosh and Paquereau, Louise and Ilbert, Olivier and Rose, Caitlin and Cox, Isabella G. and Nightingale, James W. and Robertson, Brant E. and Silverman, John D. and Koekemoer, Anton M. and Massey, Richard and McCracken, Henry Joy and Rhodes, Jason and Akins, Hollis B. and Allen, Natalie and Amvrosiadis, Aristeidis and Arango-Toro, Rafael C. and Bagley, Micaela B. and Bongiorno, Angela and Capak, Peter L. and Champagne, Jaclyn B. and Chartab, Nima and Ch{\'{a}}vez Ortiz, {\'{O}}scar A. and Chworowsky, Katherine and Cooke, Kevin C. and Cooper, Olivia R. and Darvish, Behnam and Ding, Xuheng and Faisst, Andreas L. and Finkelstein, Steven L. and Fujimoto, Seiji and Gentile, Fabrizio and Gillman, Steven and Gould, Katriona M. L. and Gozaliasl, Ghassem and Hayward, Christopher C. and He, Qiuhan and Hemmati, Shoubaneh and Hirschmann, Michaela and Jahnke, Knud and Jin, Shuowen and Khostovan, Ali Ahmad and Kokorev, Vasily and Lambrides, Erini and Laigle, Clotilde and Larson, Rebecca L. and Leung, Gene C. K. and Liu, Daizhong and Liaudat, Tobias and Long, Arianna S. and Magdis, Georgios and Mahler, Guillaume and Mainieri, Vincenzo and Manning, Sinclaire M. and Maraston, Claudia and Martin, Crystal L. and McCleary, Jacqueline E. and McKinney, Jed and McPartland, Conor J. R. and Mobasher, Bahram and Pattnaik, Rohan and Renzini, Alvio and Rich, R. Michael and Sanders, David B. and Sattari, Zahra and Scognamiglio, Diana and Scoville, Nick and Sheth, Kartik and Shuntov, Marko and Sparre, Martin and Suzuki, Tomoko L. and Talia, Margherita and Toft, Sune and Trakhtenbrot, Benny and Urry, C. Megan and Valentino, Francesco and Vanderhoof, Brittany N. and Vardoulaki, Eleni and Weaver, John R. and Whitaker, Katherine E. and Wilkins, Stephen M. and Yang, Lilan and Zavala, Jorge A.},
  title = {{COSMOS-Web: An Overview of the JWST Cosmic Origins Survey}},
  journal = {\apj},
  year = {2023},
  month = {aug},
  volume = {954},
  number = {1},
  pages = {31},
  publisher = {The American Astronomical Society},
  doi = {10.3847/1538-4357/acc2bc}
}

@article{Onoue2025,
  author = {Onoue, Masafusa and Ding, Xuheng and Silverman, John D. and Matsuoka, Yoshiki and Izumi, Takuma and Strauss, Michael A. and Ward, Charlotte and Phillips, Camryn L. and Ito, Kei and Andika, Irham T. and Aoki, Kentaro and Arita, Junya and Baba, Shunsuke and Bieri, Rebekka and Bosman, Sarah E. I. and Eilers, Anna-Christina and Fujimoto, Seiji and Habouzit, Melanie and Haiman, Zoltan and Imanishi, Masatoshi and Inayoshi, Kohei and Iwasawa, Kazushi and Jahnke, Knud and Kashikawa, Nobunari and Kawaguchi, Toshihiro and Kohno, Kotaro and Lee, Chien-Hsiu and Li, Junyao and Lupi, Alessandro and Lyu, Jianwei and Nagao, Tohru and Overzier, Roderik and Schindler, Jan-Torge and Schramm, Malte and Scoggins, Matthew T. and Shimasaku, Kazuhiro and Toba, Yoshiki and Trakhtenbrot, Benny and Trebitsch, Maxime and Treu, Tommaso and Umehata, Hideki and Venemans, Bram and Vestergaard, Marianne and Volonteri, Marta and Walter, Fabian and Wang, Feige and Yang, Jinyi and Zhang, Haowen},
  title = {{A post-starburst pathway for the formation of massive galaxies and black holes at {$z > 6$}}},
  journal = {Nature Astronomy},
  year = {2025},
  volume = {9},
  pages = {1541--1552},
  doi = {10.1038/s41550-025-02628-1},
  archivePrefix = {arXiv},
  eprint = {2409.07113},
  primaryClass = {astro-ph.GA}
}

@article{Gelli2023,
  author = {Gelli, Viola and Salvadori, Stefania and Ferrara, Andrea and Pallottini, Andrea and Carniani, Stefano},
  title = {{Quiescent Low-mass Galaxies Observed by JWST in the Epoch of Reionization}},
  journal = {\apjl},
  year = {2023},
  volume = {954},
  pages = {L11},
  doi = {10.3847/2041-8213/acee80},
  archivePrefix = {arXiv},
  eprint = {2303.13574}
}

@article{Gelli2025,
  author = {Gelli, Viola and Pallottini, Andrea and Salvadori, Stefania and Ferrara, Andrea and Mason, Charlotte and Carniani, Stefano and Ginolfi, Michele},
  title = {{Temporarily Quiescent Galaxies at Cosmic Dawn: Probing Bursty Star Formation}},
  journal = {\apj},
  year = {2025},
  volume = {985},
  pages = {126},
  doi = {10.3847/1538-4357/adc722}
}

@article{3DHST,
  author = {{Brammer}, Gabriel B. and {van Dokkum}, Pieter G. and {Franx}, Marijn and {Fumagalli}, Mattia and {Patel}, Shannon and {Rix}, Hans-Walter and {Skelton}, Rosalind E. and {Kriek}, Mariska and {Nelson}, Erica and {Schmidt}, Kasper B. and others},
  title = {{3D-HST: A Wide-field Grism Spectroscopic Survey with the Hubble Space Telescope}},
  journal = {\apjs},
  year = {2012},
  month = {jun},
  volume = {200},
  number = {2},
  pages = {13},
  doi = {10.1088/0067-0049/200/2/13},
  archivePrefix = {arXiv},
  eprint = {1204.2829},
  primaryClass = {astro-ph.CO}
}

@article{SPAM,
  author = {Rebecca L. Larson and Kelcey Davis and Hollis B. Akins and Steven L. Finkelstein and Katherine Chworowsky and Kartheik G. Iyer and Jonathan R. Trump and Jacqueline Antwi-Danso and {Arrabal Haro}, Pablo and Bren E. Backhaus and Micaela B. Bagley and Guillermo Barro and Laura Bisigello and Madisyn Brooks and Jaclyn B. Champagne and Yingjie Cheng and Nikko J. Cleri and Dan Coe and Luca Costantin and Alexander de la Vega and Mark Dickinson and Callum T. Donnan and Henry C. Ferguson and Eric Gawiser and Ananya Ganapathy and Giovanni Gandolfi and Mauro Giavalisco and Norman A. Grogin and Michaela Hirschmann and Weida Hu and Taylor A. Hutchison and Intae Jung and Jeyhan S. Kartaltepe and Dale D. Kocevski and Gene C. K. Leung and Mario Llerena and Ray A. Lucas and Faezeh Manesh and Elizabeth J. McGrath and Jessica A. Mitlehner and Casey Papovich and Pablo G. P{\'{e}}rez-Gonz{\'{a}}lez and Giulia Rodighiero and Raymond C. Simons and Lu Shen and Rachel S. Somerville and Brittany N. Vanderhoof and L. Y. Aaron Yung and Jorge A. Zavala},
  title = {{SPAM: Survey Overview and JWST/NIRCam Multi-Band Photometry Catalog}},
  journal = {arXiv e-prints},
  year = {2026},
  pages = {arXiv:2610.35570},
  doi = {10.48550/arXiv.2610.35570},
  archivePrefix = {arXiv},
  eprint = {2610.35570},
  primaryClass = {astro-ph.GA}
}

@article{Bagley2023,
  author = {Bagley, Micaela B. and Finkelstein, Steven L. and Koekemoer, Anton M. and Ferguson, Henry C. and {Arrabal Haro}, Pablo and Dickinson, Mark and Kartaltepe, Jeyhan S. and Papovich, Casey and P{\'e}rez-Gonz{\'a}lez, Pablo G. and Pirzkal, Nor and Somerville, Rachel S. and Willmer, Christopher N. A. and Yang, Guang and Yung, L. Y. Aaron and Fontana, Adriano and Grazian, Andrea and Grogin, Norman A. and Hirschmann, Michaela and Kewley, Lisa J. and Kirkpatrick, Allison and Kocevski, Dale D. and Lotz, Jennifer M. and Medrano, Aubrey and Morales, Alexa M. and Pentericci, Laura and Ravindranath, Swara and Trump, Jonathan R. and Wilkins, Stephen M. and Calabr{\`o}, Antonello and Cooper, M. C. and Costantin, Luca and de la Vega, Alexander and Hilbert, Bryan and Hutchison, Taylor A. and Larson, Rebecca L. and Lucas, Ray A. and McGrath, Elizabeth J. and Ryan, Russell and Wang, Xin and Wuyts, Stijn},
  title = {{CEERS Epoch 1 NIRCam Imaging: Reduction Methods and Simulations Enabling Early JWST Science Results}},
  journal = {\apjl},
  year = {2023},
  month = {mar},
  volume = {946},
  number = {1},
  pages = {L12},
  doi = {10.3847/2041-8213/acbb08},
  archivePrefix = {arXiv},
  eprint = {2211.02495}
}

@article{Finkelstein2025,
  author = {Finkelstein, Steven L. and Bagley, Micaela B. and {Arrabal Haro}, Pablo and Dickinson, Mark and Ferguson, Henry C. and Kartaltepe, Jeyhan S. and Kocevski, Dale D. and Koekemoer, Anton M. and Lotz, Jennifer M. and Papovich, Casey and P{\'e}rez-Gonz{\'a}lez, Pablo G. and Pirzkal, Nor and Somerville, Rachel S. and Trump, Jonathan R. and Yang, Guang and Yung, L. Y. Aaron and Fontana, Adriano and Grazian, Andrea and Grogin, Norman A. and Kewley, Lisa J. and Kirkpatrick, Allison and Larson, Rebecca L. and Pentericci, Laura and Ravindranath, Swara and Wilkins, Stephen M. and Almaini, Omar and Amor{\'i}n, Ricardo O. and Barro, Guillermo and Bhatawdekar, Rachana and Bisigello, Laura and Brooks, Madisyn and Buat, V{\'e}ronique and Buitrago, Fernando and Burgarella, Denis and Calabr{\`o}, Antonello and Castellano, Marco and Cheng, Yingjie and Cleri, Nikko J. and Cole, Justin W. and Cooper, M. C. and Cooper, Olivia R. and Costantin, Luca and Cox, Isa G. and Croton, Darren and Daddi, Emanuele and Davis, Kelcey and Dekel, Avishai and Elbaz, David and Fern{\'a}ndez, Vital and Fujimoto, Seiji and Gandolfi, Giovanni and Gardner, Jonathan P. and Gawiser, Eric and Giavalisco, Mauro and G{\'o}mez-Guijarro, Carlos and Guo, Yuchen and Gupta, Ansh R. and Hathi, Nimish P. and Harish, Santosh and Henry, Aur{\'e}lien and Hirschmann, Michaela and Hu, Weida and Hutchison, Taylor A. and Iyer, Kartheik G. and Jaskot, Anne E. and Jha, Saurabh W. and Jung, Intae and Kassin, Susan A. and Kokorev, Vasily and Kurczynski, Peter and Leung, Gene C. K. and Llerena, Mario and Long, Arianna S. and Lucas, Ray A. and Lu, Shiying and McGrath, Elizabeth J. and McIntosh, Daniel H. and Merlin, Emiliano and Mobasher, Bahram and Morales, Alexa M. and Napolitano, Lorenzo and Pacucci, Fabio and Pandya, Viraj and Rafelski, Marc and Rodighiero, Giulia and Rose, Caitlin and Santini, Paola and Seill{\'e}, Lise-Marie and Simons, Raymond C. and Shen, Lu and Straughn, Amber N. and Tacchella, Sandro and Taylor, Anthony J. and Vanderhoof, Brittany N. and Vega-Ferrero, Jes{\'u}s and Weiner, Benjamin J. and Willmer, Christopher N. A. and Zhu, Peixin and Bell, Eric F. and Wuyts, Stijn and Holwerda, Benne W. and Wang, Xin and Wang, Weichen and Zavala, Jorge A. and {CEERS collaboration}},
  title = {{The Cosmic Evolution Early Release Science Survey (CEERS)}},
  journal = {\apjl},
  year = {2025},
  month = {apr},
  volume = {983},
  number = {1},
  pages = {L4},
  doi = {10.3847/2041-8213/adbbd3}
}

@article{Cox2026,
  author = {Cox, Isa G. and Kartaltepe, Jeyhan S. and Bagley, Micaela B. and Finkelstein, Steven L. and Rose, Caitlin and Khostovan, Ali Ahmad and Chworowsky, Katherine and Ilbert, Olivier and Koekemoer, Anton M. and Ferguson, Henry C. and {Arrabal Haro}, Pablo and Backhaus, Bren E. and Dickinson, Mark and Fontana, Adriano and Guo, Yuchen and Grazian, Andrea and Grogin, Norman A. and Harish, Santosh and Hathi, Nimish P. and Holwerda, Benne W. and Iyer, Kartheik G. and Kewley, Lisa J. and Kirkpatrick, Allison and Kocevski, Dale D. and Larson, Rebecca L. and Lotz, Jennifer M. and Lucas, Ray A. and Pacucci, Fabio and Papovich, Casey and Pentericci, Laura and P{\'e}rez-Gonz{\'a}lez, Pablo G. and Pirzkal, Nor and Ravindranath, Swara and Somerville, Rachel S. and Trump, Jonathan R. and Wilkins, Stephen M. and Yang, Guang and Yung, L. Y. Aaron},
  title = {{The CEERS Photometric and Physical Parameter Catalog}},
  journal = {\apj},
  year = {2026},
  month = {jul},
  volume = {1005},
  number = {1},
  pages = {62},
  doi = {10.3847/1538-4357/ae6f13}
}

@article{Backhaus2025,
  author = {Backhaus, Bren E. and Kirkpatrick, Allison and Yang, Guang and Troiani, Gregory and Hamblin, Kurt and Kartaltepe, Jeyhan S. and Kocevski, Dale D. and Koekemoer, Anton M. and Lambrides, Erini and Papovich, Casey and Ronayne, Kaila},
  title = {{MEGA Mass Assembly with JWST: The MIRI EGS Galaxy and Active Galactic Nucleus Survey}},
  journal = {\aj},
  year = {2025},
  month = {dec},
  volume = {170},
  number = {6},
  pages = {300},
  doi = {10.3847/1538-3881/ae0cc4}
}

@misc{reback2020pandas,
  author = {{The pandas development team}},
  title = {{pandas-dev/pandas: Pandas}},
  year = {2023},
  month = {dec},
  publisher = {Zenodo},
  version = {2.1.4},
  doi = {10.5281/zenodo.10304236}
}

@inproceedings{mckinney-proc-scipy-2010,
  author = {McKinney, Wes},
  editor = {{S}t\'efan van der {W}alt and {J}arrod {M}illman},
  title = {{D}ata {S}tructures for {S}tatistical {C}omputing in {P}ython},
  booktitle = {{P}roceedings of the 9th {P}ython in {S}cience {C}onference},
  year = {2010},
  pages = {56--61},
  doi = {10.25080/Majora-92bf1922-00a}
}

@article{Byler2017,
  author = {Byler, Nell and Dalcanton, Julianne J. and Conroy, Charlie and Johnson, Benjamin D.},
  title = {{Nebular Continuum and Line Emission in Stellar Population Synthesis Models}},
  journal = {\apj},
  year = {2017},
  volume = {840},
  number = {1},
  pages = {44},
  doi = {10.3847/1538-4357/aa6c66},
  archivePrefix = {arXiv},
  eprint = {1611.08305}
}

@article{Ferland2013,
  author = {Ferland, G. J. and Porter, R. L. and van Hoof, P. A. M. and Williams, R. J. R. and Abel, N. P. and Lykins, M. L. and Shaw, G. and Henney, W. J. and Stancil, P. C.},
  title = {{The 2013 Release of Cloudy}},
  journal = {Revista Mexicana de Astronom{\'i}a y Astrof{\'i}sica},
  year = {2013},
  volume = {49},
  number = {1},
  pages = {137--163},
  doi = {10.22201/ia.30618649e.2013.49.01.15},
  archivePrefix = {arXiv},
  eprint = {1302.4485}
}

@inproceedings{Perrin2014,
  author = {Perrin, Marshall D. and Sivaramakrishnan, Anand and Lajoie, Charles-Philippe and Elliott, Erin and Pueyo, Laurent and Ravindranath, Swara and Albert, Lo{\"i}c},
  editor = {Oschmann, Jr., J. M. and Clampin, M. and Fazio, G. G. and MacEwen, H. A.},
  title = {{Updated point spread function simulations for {JWST} with {WebbPSF}}},
  booktitle = {Space Telescopes and Instrumentation 2014: Optical, Infrared, and Millimeter Wave},
  series = {Proceedings of SPIE},
  year = {2014},
  volume = {9143},
  pages = {91433X},
  doi = {10.1117/12.2056689}
}

@inproceedings{Perrin2012,
  author = {Perrin, Marshall D. and Soummer, R{\'e}mi and Elliott, Erin M. and Lallo, Matthew D. and Sivaramakrishnan, Anand},
  editor = {Clampin, M. C. and Fazio, G. G. and MacEwen, H. A. and Oschmann, Jr., J. M.},
  title = {{Simulating point spread functions for the {James Webb Space Telescope} with {WebbPSF}}},
  booktitle = {Space Telescopes and Instrumentation 2012: Optical, Infrared, and Millimeter Wave},
  series = {Proceedings of SPIE},
  year = {2012},
  volume = {8442},
  pages = {84423D},
  doi = {10.1117/12.925230}
}

@techreport{Perrin2011,
  author = {Perrin, Marshall},
  title = {{Improved {PSF} Simulations for {James Webb}: Methods, Algorithms, and Validation}},
  year = {2011},
  number = {JWST-STScI-002469, SM-12},
  type = {Technical Report},
  institution = {Space Telescope Science Institute},
  url = {https://www.stsci.edu/~mperrin/software/webbpsf/Improved_PSFs_for_Webb.pdf}
}

@article{UrbanoStawinski24,
  author = {{Urbano Stawinski}, Stephanie M. and {Cooper}, M.~C. and {Forrest}, Ben and {Muzzin}, Adam and {Marchesini}, Danilo and {Wilson}, Gillian and {Gomez}, Percy and {McConachie}, Ian and {Marsan}, Z. Cemile and {Annuziatella}, Marianna and {Chang}, Wenjun},
  title = {{Spectroscopic Confirmation of an Ultra-Massive Galaxy in a Protocluster at z {\ensuremath{\sim}} 4.9}},
  journal = {The Open Journal of Astrophysics},
  year = {2024},
  month = {jun},
  volume = {7},
  pages = {46},
  doi = {10.33232/001c.120087},
  archivePrefix = {arXiv},
  eprint = {2404.16036},
  primaryClass = {astro-ph.GA}
}

@article{Zhang2026Morphology,
  author = {Zhang, Yunchong and Miller, Tim B. and Price, Sedona H. and others},
  title = {{Everything Every Band All at Once. I. A Global Morphology Catalog in A2744 Based on UNCOVER/MegaScience}},
  journal = {\apjs},
  year = {2026},
  volume = {285},
  pages = {62},
  doi = {10.3847/1538-4365/ae82f7},
  archivePrefix = {arXiv},
  eprint = {2603.00380}
}

@article{Wang2025UVCANDELS,
  author = {Wang, Xin and Teplitz, Harry I. and Smith, Brent M. and others},
  title = {{The Lyman Continuum Escape Fraction of Star-forming Galaxies at $2.4\lesssim z\lesssim3.0$ from UVCANDELS}},
  journal = {\apj},
  year = {2025},
  volume = {980},
  pages = {74},
  doi = {10.3847/1538-4357/ada4ab},
  archivePrefix = {arXiv},
  eprint = {2308.09064}
}

@article{Schouws2025,
  author = {Schouws, Sander and Bouwens, Rychard J. and Ormerod, Katherine and others},
  title = {{Detection of [O III]$_{88\,\mu\mathrm{m}}$ in JADES-GS-z14-0 at $z=14.1793$}},
  journal = {\apj},
  year = {2025},
  volume = {988},
  pages = {19},
  doi = {10.3847/1538-4357/adbf1b}
}

@misc{BrammerValentino2025DJA44,
  author = {Brammer, Gabriel and Valentino, Francesco},
  title = {{The DAWN JWST Archive: Compilation of Public NIRSpec Spectra}},
  year = {2025},
  publisher = {Zenodo},
  howpublished = {Zenodo data release, version 4.4},
  doi = {10.5281/zenodo.15472354},
  url = {https://zenodo.org/records/15472354}
}

@article{Fumagalli2016,
  author  = {Fumagalli, Mattia and Franx, Marijn and van Dokkum, Pieter
             and Whitaker, Katherine E. and Skelton, Rosalind E.
             and Brammer, Gabriel and Nelson, Erica and Maseda, Michael
             and Momcheva, Ivelina and Kriek, Mariska and Labb{\'e}, Ivo
             and Lundgren, Britt and Rix, Hans-Walter},
  title   = {Ages of Massive Galaxies at {$0.5 < z < 2.0$} from
             {3D-HST} Rest-frame Optical Spectroscopy},
  journal = {\apj},
  year    = {2016},
  volume  = {822},
  number  = {1},
  pages   = {1},
  doi     = {10.3847/0004-637X/822/1/1}
}

\end{document}